\documentclass{article}

\usepackage[utf8]{inputenc} 
\usepackage[T1]{fontenc}    
\usepackage{lmodern}
\usepackage[letterpaper,margin=1in]{geometry}
\usepackage{hyperref}       
\usepackage{url}            
\usepackage{booktabs,tabularx,array}       
\usepackage{amsfonts}       
\usepackage{nicefrac}       
\usepackage{microtype}      
\usepackage{amsmath}
\usepackage{graphicx}
\usepackage{natbib}
\setcitestyle{authoryear,round,semicolon,aysep={},yysep={,}}
\hypersetup{hidelinks}
\usepackage{doi}
\usepackage{bm}
\usepackage{tikz}
\usetikzlibrary{arrows.meta}
\usepackage{amssymb}
\usepackage{multicol}
\usepackage{multirow}
\usepackage{float}
\usepackage{enumitem}
\usepackage[capitalize]{cleveref}
\usepackage[title]{appendix}
\usepackage{icomma}
\usepackage{lineno}
\usepackage{caption}
\usepackage{subcaption}

\title{Evaluating measurement error correction methods for causal inference with environmental exposures}

\date{} 

\author{%
\parbox{0.95\textwidth}{\centering
  Yiran Wang\textsuperscript{1},
  Yiming Peng\textsuperscript{2},
  Xiao Wu\textsuperscript{3}, and
  Kuan Liu\textsuperscript{1,*}\\[0.8em]
  \small
  \textsuperscript{1}Institute of Health Policy, Management and Evaluation,
  Dalla Lana School of Public Health, University of Toronto,
  Toronto, ON, Canada\\[0.4em]
  \textsuperscript{2}Division of Biostatistics,
  Dalla Lana School of Public Health, University of Toronto,
  Toronto, ON, Canada\\[0.4em]
  \textsuperscript{3}Department of Biostatistics,
  Mailman School of Public Health, Columbia University,
  New York, NY, USA\\[0.8em]
  \textsuperscript{*}Corresponding author: Kuan Liu,
  \href{mailto:kuan.liu@utoronto.ca}{\texttt{kuan.liu@utoronto.ca}}\\[0.8em]
  \textbf{ORCID:}\\
  Yiran Wang: \href{https://orcid.org/0000-0003-1158-8367}{0000-0003-1158-8367}\\
  Yiming Peng: \href{https://orcid.org/0009-0008-7154-2815}{0009-0008-7154-2815}\\
  Xiao Wu: \href{https://orcid.org/0000-0002-4884-657X}{0000-0002-4884-657X}\\
  Kuan Liu: \href{https://orcid.org/0000-0002-5017-1276}{0000-0002-5017-1276}%
}%
}

\begin{document}
\maketitle
\clearpage

\begin{abstract}
Environmental health studies rarely measure true exposures directly, relying instead on modeled predictions, nearby monitors, or self-reported surrogates that introduce measurement error and can bias causal effect estimates. This review examines regression calibration, simulation extrapolation, multiple imputation, and likelihood and Bayesian approaches, comparing their target estimands, auxiliary data requirements, modeling assumptions, uncertainty propagation, and integration with causal inference for continuous exposures. Because few methods combine measurement error correction with causal estimation under comparable designs, we conduct a simulation study comparing two internal-validation workflows: regression calibration with generalized propensity score matching (RC-GPS) and multiple imputation with Bayesian additive regression trees (MI-BART). Across varying reliability, confounding, error mechanisms, misspecification, and sample and validation sizes, MI-BART generally achieves lower root mean squared error (RMSE) and better recovery of nonlinear exposure--response curves, while RC-GPS shows less deterioration in RMSE and coverage under the heteroscedastic error examined. Yet both face coverage challenges: RC-GPS loses overall coverage when matching fails, and persistent positive bias lowers MI-BART coverage under strong confounding, misspecified error models, or a small validation fraction. We synthesize these findings into a practical decision framework for environmental health research.

\end{abstract}


\section{Introduction}
\label{sec:introduction}

A central objective of environmental epidemiology is to quantify the health effects of environmental exposures. Accurate exposure assessment, however, remains a major methodological challenge, particularly in large population-based studies where direct exposure measurements are often unavailable at the locations and times of interest. For example, in Ontario, Canada, the provincial ambient air quality monitoring network operated only 38 stations in 2023 across a geographic area of more than one million square kilometers~\citep{ontario2025aq}. Consequently, epidemiological studies often rely on indirect exposure assessment approaches, assigning exposures to individuals or geographic areas using model-based predictions or measurements from nearby monitoring stations~\citep{sheppard2012}. 

Even when environmental concentrations are accurately measured or predicted at residential locations, they may not adequately represent individual exposures due to differences in mobility, time-activity patterns, and indoor infiltration. The recent MELONS study in the United Kingdom illustrates the implications of such discrepancies for environmental epidemiology. Using data from 61,797 UK Biobank participants, the study found that correcting for measurement error in assigned air pollution exposures generally resulted in larger estimated health effects and wider confidence intervals~\citep{evangelopoulos2025measurement}. Exposure measurement error may also arise from the measurement process itself, including instrument calibration, laboratory procedures, and sensitivity to environmental conditions~\citep{epa2017qa,crilley2018}. Regardless of its source, exposure measurement error can bias estimated exposure--response relationships and affect the validity of statistical inference, with consequences depending on the underlying error mechanism and health outcome model~\citep{edwards2017}.

Existing reviews describe how environmental exposure measurement error arises, how it affects health effect estimates, and how validation data or other auxiliary information can be used to correct for it~\citep{spiegelman2010,sheppard2012,wuyou2019}. General statistical guidance further explains the assumptions, data requirements, and implementation of established correction methods~\citep{keogh2020,shaw2020}. The choice of measurement error correction method depends on the study design, available auxiliary information, and underlying measurement error mechanism. When the objective is causal inference, additional considerations arise regarding the target causal estimand and its identification assumptions. Identification of causal effects typically relies on consistency, conditional exchangeability, positivity, and the stable unit treatment value assumption, formulated with respect to the true exposure~\citep{hernan2020, rubin1980}. Correcting for measurement error does not address violations of these causal assumptions. 

A growing body of methodological research has sought to integrate exposure measurement error correction into causal inference frameworks, with several developments motivated by applications in environmental epidemiology. For example, \citet{wu2019} developed a regression calibration approach using validation data to account for measurement error in a continuous air pollution exposure and subsequently estimated causal contrasts between categories of the true exposure. \citet{josey2023} combined regression calibration and Bayesian modeling in a multiple imputation framework to estimate a continuous causal exposure--response function for fine particulate matter, propagating uncertainty arising from measurement error correction. More recently, \citet{richardson2025} developed a corrected score approach to estimate a marginal causal effect without validation data, assuming instead classical Gaussian error with a known or estimated error variance. These methodological advances have broadened the range of approaches available to environmental epidemiologists. However, practical guidance remains limited on how to determine which approach is appropriate for a given study, how to implement it properly, and what trade-offs in estimation and inference to anticipate under different study conditions, especially in the context of causal estimation.

The objective of this methodological review is to provide practical guidance on accounting for exposure measurement error when estimating the causal effects of continuous environmental exposures. We review established measurement error correction methods, including regression calibration, simulation extrapolation, multiple imputation, and likelihood-based and Bayesian approaches. Our comparison examines the statistical targets for which these methods were originally developed and how they can be integrated into causal inference frameworks, with particular attention to causal estimands, auxiliary data requirements, modeling assumptions, and uncertainty propagation. Although the review covers several broad classes of measurement error correction methods, relatively few specific approaches have been developed for causal estimation with continuous environmental exposures, and differences in their targets and data requirements limit direct comparison. To investigate practical implementation trade-offs, we conduct a comprehensive simulation study comparing two approaches that target the same marginal causal exposure–response function under a common internal validation design. We examine their estimation accuracy, ability to recover nonlinear exposure--response relationships, and inferential performance across a range of measurement error mechanisms, model specifications, and study conditions. Finally, we synthesize the methodological review and simulation findings into a practical decision framework to guide method selection and implementation in environmental epidemiology. We also discuss limitations of existing approaches and highlight directions for future methodological research.

\section{Exposure Error Mechanisms and Causal Identification}
\label{sec:background}

Let $A$ denote the true continuous environmental exposure of interest, $W$ an error-prone measure of $A$, $Y$ the health outcome, and $C$ a
vector of pre-exposure covariates. For example, in a cohort study of long-term air pollution exposure and mortality, $A$ may represent an
individual's annual average personal exposure to fine particulate matter (PM$_{2.5}$), and $Y$ an indicator of death during a subsequent five-year follow-up. In the absence of direct personal exposure measurements throughout the exposure window, $W$ may be obtained from personal monitoring on selected days, measurements from nearby monitoring stations, or model-based exposure predictions~\citep{sheppard2012}.

\subsection{Exposure Measurement Error}
\label{sec:error}

Two commonly considered additive measurement error structures are classical and Berkson error~\citep{carroll2006,sheppard2012}. Under classical measurement error,
\begin{equation}
    W = A + U, \qquad E(U\mid A)=0,
    \label{eq:classical}
\end{equation}
where $U$ denotes the measurement error. Under Berkson measurement
error,
\begin{equation}
    A = W + U, \qquad E(U\mid W)=0.
    \label{eq:berkson}
\end{equation}
Classical error characterizes variation in measured exposures around the true exposure, such as temporally sampled personal measurements, whereas Berkson error captures variation of true exposures around an assigned exposure value, such as a shared area-level concentration. Standard additive error models often further assume independence of $U$ from $A$ and $W$, respectively. The conditional mean-zero formulations in Equations~\eqref{eq:classical} and~\eqref{eq:berkson} allow for heteroscedastic measurement error.

The consequences of exposure measurement error depend on both the measurement error structure and the outcome model. Consider a simple linear outcome model for mortality risk, $E(Y\mid A=a)=\beta_0+\beta_A a$, and assume that $E(Y\mid A,W)=E(Y\mid A)$. The population regression coefficient obtained by replacing $A$ with $W$ is $\beta_W = \operatorname{Cov}(W,Y)/\operatorname{Var}(W) = \beta_A \operatorname{Cov}(W,A)/\operatorname{Var}(W).$ Under classical error, the assumptions imply $\operatorname{Cov}(W,Y)=\operatorname{Cov}(A,Y)$ and $\operatorname{Var}(W)=\operatorname{Var}(A)+\operatorname{Var}(U)$. Thus,
\[
\beta_W
=
\frac{\operatorname{Cov}(A,Y)}
     {\operatorname{Var}(A)+\operatorname{Var}(U)}
=
\lambda\beta_A,
\qquad
\lambda=
\frac{\operatorname{Var}(A)}
     {\operatorname{Var}(A)+\operatorname{Var}(U)},
\]
where $\lambda$ is the reliability ratio. Since $\lambda$ is strictly less than 1 whenever $\operatorname{Var}(U)>0$, classical error attenuates $\beta_W$ toward zero~\citep{cochran1968}. Under Berkson error, because $E(A\mid W)=W$, iterated expectation gives $E(Y\mid W)=E(\beta_0+\beta_A A\mid W)=\beta_0+\beta_A W$, so $\beta_W=\beta_A$~\citep{zeger2000}. Preserving the linear slope still inflates sampling variance relative to observing $A$. Moreover, when the conditional mean outcome $g(A)$ is nonlinear in exposure, averaging over Berkson error generally gives $E\{g(A)\mid W\}\neq g\{E(A\mid W)\}$. Thus, even when $E(A\mid W)=W$, Berkson error can bias the estimated exposure--response curve.

\subsection{Causal Inference with Error-Prone Exposures}
\label{sec:causal}

Let $Y(a)$ denote the potential outcome under an intervention that
sets the true exposure to $a$. The average population risk under that intervention is $\mu(a)=E\{Y(a)\}$. For a continuous exposure, these risks form the causal exposure--response function~\citep{wu2024}.

\begin{figure}[!htbp]
\centering
    \includegraphics[width=0.35\textwidth]{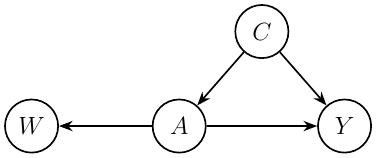}
\caption{A basic causal diagram for exposure measurement error. $A$ denotes true exposure, $W$ its measured value, $Y$ the outcome, and $C$ pre-exposure common causes of $A$ and $Y$.}
\label{fig:basic-dag}
\end{figure}

In Figure~\ref{fig:basic-dag}, the arrow $A\to Y$ represents the causal relationship of interest. Let $C$ denote measured characteristics that precede the exposure period, such as socioeconomic circumstances, and may influence both exposure and mortality. When $A$ is observed, identification of $\mu(a)$ relies on four standard assumptions~\citep{hernan2020,rubin1980}:
\begin{enumerate}[label=(\arabic*), nosep, leftmargin=2em]
  \item \textit{Consistency}: $Y = Y(a)$ whenever $A = a$.
  \item \textit{Conditional exchangeability}: $Y(a) \perp A \mid C$ for all $a$.
  \item \textit{Positivity}: $f_{A\mid C}(a \mid c) > 0$ for all $a$ of interest and all $c$ in the support of $C$.
  \item \textit{Stable unit treatment value assumption}: no interference across units and no hidden versions of exposure.
\end{enumerate}
Under these conditions, $\mu(a)$ is identified via standardization,
\begin{equation}
\mu(a) = E\{E(Y\mid A=a,C)\}.
\label{eq:standardization}
\end{equation}

When only $W$, $C$, and $Y$ are observed, causal identification breaks down even if assumptions (1)--(4) hold for $A$. Under the structure in Figure~\ref{fig:basic-dag}, $W$ satisfies the nondifferential measurement error, or surrogacy, condition~\citep{carroll2006},
\begin{equation}
Y \perp W \mid A, C.
\label{eq:surrogacy}
\end{equation}
Even under Equation~\eqref{eq:surrogacy}, the observed conditional mean outcome satisfies
\[
E(Y\mid W=w, C=c) = \int E(Y\mid A=a, C=c)\, f_{A\mid W,C}(a\mid w, c)\, da,
\]
which averages the true conditional outcome over the unobserved distribution of $A$ given $W$ and $C$ rather than evaluating it at $A=w$. Consequently, substituting $W$ for $A$ in Equation~\eqref{eq:standardization} generally fails to identify $\mu(a)$, and overlap in $W$ does not establish positivity in $A$. Identifying $\mu(a)$ therefore requires combining causal identification assumptions with auxiliary measurement information linking $W$ to $A$, as reviewed in the next two sections.

\section{Measurement Error Correction Methods}\label{sec:me-correction}

\subsection{Overview of Existing Approaches}\label{sec:me-overview}

In environmental health studies, investigators can account for exposure measurement error using methods such as regression calibration~\citep{carroll1990}, simulation extrapolation (SIMEX)~\citep{cook1994}, multiple imputation~\citep{cole2006}, and joint likelihood or Bayesian modeling~\citep{richardson1993,carroll2006,yi2021handbook}. Recent methodological extensions adapt these foundations to spatially correlated exposure prediction errors~\citep{alexeeff2016}, two-stage sandwich inference~\citep{boe2024}, and external calibration standards~\citep{yu2024}.

The choice among these methods depends in part on the information available about exposure measurement error. Validation studies provide such information by pairing the recorded exposure $W$ with a reference measurement of the true exposure $A$. These pairs may come from a subset of study participants in an internal validation study, or from a separate sample in an external validation study. Internal validation data can support all four frameworks, including approaches that model the conditional distribution of $A$ given $W$, covariates, and $Y$, whereas external validation studies typically lack the study outcome and restrict method choice to procedures that transport an external error or calibration relationship. In either setting, reliable correction rests on validation sample adequacy, meaning sufficient sample size and coverage across the relevant exposure and covariate ranges~\citep{spiegelman1991,nab2021}, and on transportability of the estimated relationship to the unvalidated study units~\citep{li2026}. Reference measurements may also contain error themselves, requiring assumptions about bias and error dependence relative to $W$~\citep{wacholder1993,spiegelman1997}. When validation data are unavailable, replicate measurements of $W$ with independent classical errors and equal variances can still identify the error variance, enabling variance-based corrections such as SIMEX, replicate-based regression calibration, and likelihood approaches~\citep{buonaccorsi2010,devanarayan2002}.

All four frameworks were originally developed for conditional regression parameters rather than directly for marginal causal curves such as $\mu(a)$. In this section, we therefore compare them on a common target $\beta_A$, the coefficient of true exposure $A$ in a specified outcome model adjusted for covariates $C$. In general, $\beta_A$ need not equal a marginal causal contrast. Under the assumptions of Section~\ref{sec:causal}, it coincides with a per-unit marginal contrast on the link scale when the outcome model is correctly specified with a collapsible link, linear in exposure on that scale, and free of exposure--confounder interactions. For example, $\beta_A$ equals $\mu(a+1)-\mu(a)$ under an identity link and $\log\mu(a+1)-\log\mu(a)$ under a log link, while a conditional log odds ratio generally differs from its marginal counterpart.

Because estimating $\beta_A$ under exposure measurement error links the outcome model to the measurement error process, covariates can enter these two components differently. Outcome-model covariates $C$ adjust for confounding in the health model, whereas auxiliary measurement or exposure covariates $D$, such as monitor type, season, or spatial predictors, help predict true exposure or its measurement error and often overlap with $C$ without needing to be identical~\citep{tang2026rc}. For methods that fit a separate calibration or imputation model, compatibility with the outcome model governs how $C$ and $D$ enter the analysis. Any covariate in $C$ that helps predict $A$ given $W$ should also enter the calibration or imputation model to avoid bias. Restrictions on extra covariates in $D$ omitted from $C$ depend on the method: regression calibration requires that such variables do not independently predict the mean outcome given $(A,C)$~\citep{boe2023}, while multiple imputation can incorporate auxiliary variables associated with $Y$ when the imputation model properly represents their joint relationships with $(A,W,C,Y)$~\citep{collins2001}. In addition, the calibration or imputation model must align with the functional forms and interactions specified in the outcome model. \Cref{tab:me-methods} summarizes how the four frameworks target $\beta_A$, what auxiliary error information they require, and how they propagate uncertainty. The subsections below examine these approaches in detail before we return to marginal causal estimation of $\mu(a)$ in Section~\ref{sec:me-causal}.

\begin{table}[!htbp]
\centering
\caption{Estimating the coefficient of true exposure in a specified outcome model.}
\label{tab:me-methods}
\small
\renewcommand{\arraystretch}{1.14}
\begin{tabularx}{\linewidth}{@{}>{\raggedright\arraybackslash}p{2.05cm}>{\raggedright\arraybackslash}X>{\raggedright\arraybackslash}X>{\raggedright\arraybackslash}X@{}}
\toprule
Approach & Data and assumptions & How $\beta_A$ is estimated & Uncertainty in the estimate \\
\midrule
Regression calibration & Validation pairs or replicates under an error model, with nondifferential error & Fit the outcome model using the estimated mean $E(A\mid W,D)$ & Two-stage sandwich variance or bootstrap of both stages \\
\addlinespace
SIMEX & A classical error model with known or estimable variance (or spatial covariance) & Add simulated error and use coefficient changes to predict the coefficient at zero error & Analytic variance or bootstrap for the full procedure \\
\addlinespace
Multiple imputation & Internal validation with outcomes, or external calibration with additional modeling assumptions & Fit the outcome model in each completed dataset and pool the estimates of $\beta_A$ & Within- and between-imputation variance or a procedure-specific bootstrap \\
\addlinespace
Likelihood or Bayesian & Validation data, replicates, external error information, or identifying model restrictions & Estimate $\beta_A$ from a joint model that accounts for the unobserved true exposures & Likelihood-based confidence interval or posterior credible interval \\
\bottomrule
\end{tabularx}
\end{table}

\subsection{Regression Calibration Methods}\label{sec:me-rc}

Regression calibration is a two-stage plug-in method that replaces the unobserved exposure $A$ in the outcome model with an estimate of the conditional mean $E(A\mid W,D)$~\citep{carroll1990}. This calibration function is typically fitted by regressing reference measurements $A$ on $W$ and $D$ in a validation sample, or constructed via linear best prediction from replicate measurements of $W$ under additive classical error when no reference measurement is available~\citep{rosner1992}. Applying the fitted calibration model to unvalidated main-study units requires transportability of the conditional mean $E(A\mid W,D)$. In an internal validation design, this condition holds when validation selection is independent of $A$ given $W$ and $D$, as under random or covariate-stratified sampling, though validation inclusion depending on unobserved $A$ or on $Y$ can violate it unless accounted for. In an external validation design, direct transportability of $E(A\mid W,D)$ is stronger and is typically justified when both the measurement error process and the conditional exposure distribution given $D$ match the main study. Recent extensions relax this requirement by transporting only the measurement error model for $W$ given $A$ and $D$ from the external sample and reconstructing the calibration parameters using main-study moments~\citep{li2026}.

To formalize when conditional-mean substitution identifies $\beta_A$,  consider first a linear outcome model, $E(Y\mid A,C)=\beta_0+\beta_A A+\beta_C^\top C$. Identification rests on two conditional-expectation assumptions. First, mean surrogacy requires $E(Y\mid A,W,C,D)=E(Y\mid A,C)$, extending Equation~\eqref{eq:surrogacy} to rule out direct effects of $W$ or $D$ on mean outcome given $A$ and $C$. Second, the conditional-mean assumption specifies $E(A\mid W,C,D)=E(A\mid W,D)$, which holds automatically whenever $C\subseteq D$ and otherwise requires that any covariates in $C$ omitted from $D$ provide no additional information about mean true exposure given $W$ and $D$. Under these two conditions, we have
\begin{equation*}
E(Y\mid W,C,D)
= E\{E(Y\mid A,C)\mid W,C,D\}
= \beta_0+\beta_A E(A\mid W,D)+\beta_C^\top C.
\end{equation*}
Because the residual $A-E(A\mid W,D)$ has mean zero given $W$, $C$, and $D$ under the conditional-mean assumption, it behaves like a Berkson error and does not bias the linear slope. Provided both the calibration and outcome models are correctly specified and $E(A\mid W,D)$ retains non-collinear variation given $C$, regressing $Y$ on $\widehat{E}(A\mid W,D)$ and $C$ consistently estimates $\beta_A$.

In nonlinear outcome models, such as logistic regression, conditional-mean substitution generally provides only an approximation because averaging the nonlinear response function over the conditional distribution of $A$ given $W$, $C$, and $D$ differs from evaluating it at the conditional mean exposure. Under the same surrogacy and conditional-mean assumptions, a second-order Taylor expansion shows that the leading approximation error is proportional to $\beta_A^2\operatorname{Var}(A\mid W,C,D)$ and the local curvature of the response function~\citep{carroll1990}. The approximation is therefore most accurate when $\beta_A^2\operatorname{Var}(A\mid W,C,D)$ is small or the response function is nearly linear over the conditional range of $A$, whereas strong exposure effects, pronounced curvature, or large conditional variance can lead to residual bias. Second-order extensions for logistic regression incorporate estimates of the conditional variance alongside the conditional mean to reduce this approximation error without specifying a full parametric measurement error distribution~\citep{kuha1994}. A distinct complication arises in Cox proportional hazards models, where the induced hazard depends on the conditional exposure distribution among units still at risk over follow-up, so ordinary regression calibration typically relies on a rare-event approximation in addition to small $\beta_A^2\operatorname{Var}(A\mid W,C,D)$~\citep{prentice1982}.

Because regression calibration plugs estimated exposures $\widehat{E}(A\mid W,D)$ into the outcome model, naive second-stage standard errors treat the calibrated exposure as fixed and ignore estimation uncertainty in the first-stage calibration parameters. In addition, the residual $A-E(A\mid W,D)$ can induce heteroscedasticity or overdispersion in the outcome model  whenever $\operatorname{Var}(A\mid W,C,D)$ depends on $W$, $C$, or $D$, further invalidating naive model-based standard errors. Accounting for uncertainty from both stages requires variance estimators tailored to the study design. Under independent external validation, analytic variance formulas can be derived via the multivariate delta method when the corrected slope is expressed in closed form~\citep{rosner1990}. More generally, and especially under internal validation where validated units contribute to both stages, stacking the calibration and outcome estimating equations produces a two-stage M-estimation sandwich variance that captures cross-stage covariance and heteroscedasticity~\citep{stefanski2002,boe2024}. Alternatively, a joint bootstrap refits both stages in every resample while preserving the validation or replicate sampling design, any overlap between stages, and any spatial or cluster-level dependence.

\subsection{Simulation Extrapolation Methods}\label{sec:me-simex}

While regression calibration models the conditional expectation of true exposure given the observed data, SIMEX is a functional method that makes no distributional assumption on the unobserved exposure $A$~\citep{cook1994}. Instead, SIMEX targets additive classical measurement error as in Equation~\eqref{eq:classical}, where $U$ is mean zero and independent of $A$, $C$, and $Y$ with known or estimable variance $\sigma_U^2$, and does not correct pure Berkson error. For a grid of nonnegative noise levels $t \ge 0$ and $b = 1,\dots,B$ Monte Carlo replicates, the simulation step constructs pseudo-exposures $W_{ib}(t) = W_i + \sqrt{t}\,\sigma_U Z_{ib}$ using independent standard normal draws $Z_{ib}$, inflating the total error variance to $(1+t)\sigma_U^2$. Refitting the outcome model to each simulated dataset and averaging the resulting exposure coefficients across $b$ traces how measurement error distorts $\hat{\beta}_A$ as a function of $t$, with $t=0$ corresponding to the observed data and $t=-1$ corresponding to zero error. The extrapolation step then fits a parametric curve to these averages across $t$ and evaluates it at $t=-1$. Because the true bias trajectory in $t$ is rarely known except in simple models, SIMEX is generally approximately consistent rather than exact. Quadratic extrapolation is widely used for numerical stability but often under-corrects bias when measurement error is large or the outcome model is strongly nonlinear, whereas nonlinear rational extrapolants can approximate attenuation curves more closely at the cost of higher variance and reduced stability~\citep{carroll2006}.

Standard SIMEX is typically implemented with independent normal errors and a known or separately estimated $\sigma_U^2$, with known observation-specific error variances accommodated directly. These parametric error assumptions are frequently violated in environmental exposure data. When replicate measurements are available, empirical SIMEX constructs pseudo-errors directly from random weighted differences among the observed replicates, accommodating unknown and heteroscedastic error variances without a parametric variance model~\citep{devanarayan2002}. When exposures arise from spatial prediction models whose errors correlate across locations, spatial SIMEX generates spatially correlated pseudo-noise from an estimated spatial error covariance matrix~\citep{alexeeff2016}. A practical limitation in environmental applications is that comparing model predictions with readings at held-out monitoring sites estimates only the total spatial error covariance and cannot separate its classical and Berkson components. Because spatial SIMEX corrects only the classical component, applying it requires assuming a classical error proportion and checking sensitivity across plausible values.

Quantifying uncertainty for SIMEX estimates requires separating Monte Carlo simulation noise from sampling variability. The dispersion of estimates across $b=1,\dots,B$ at a fixed noise level $t$ reflects only simulation error and does not measure the sampling variance of the extrapolated estimate. Instead, when $\sigma_U^2$ is known, sampling variance can be estimated with the jackknife variance estimator, which subtracts the Monte Carlo variance of the $B$ simulated estimates from their average naive variance at each level $t$ and extrapolates that difference to $t=-1$~\citep{stefanski1995}. More generally, asymptotic normality and sandwich standard errors can be derived from stacked estimating equations that jointly account for the simulation averages, the extrapolation fit, and, when $\sigma_U^2$ is unknown, estimation of the measurement error variance~\citep{carroll1996}. Alternatively, a bootstrap that accounts for the data dependence structure and repeats the entire procedure, including re-estimating $\sigma_U^2$ or the spatial error covariance, captures all sources of sampling variability, although running the Monte Carlo simulation in every resample is computationally intensive.

\subsection{Multiple Imputation Methods}\label{sec:me-mi}

Rather than substituting a single conditional mean as in regression calibration or extrapolating classical error variance as in SIMEX, multiple imputation treats the unobserved exposure $A$ as missing data and draws from its conditional distribution given the observed data, $p(A\mid W,C,D,Y)$~\citep{cole2006}. Notably, this distribution conditions on the outcome $Y$, because omitting $Y$ breaks the conditional dependence between $A$ and $Y$ given $W$, $C$, and $D$ and typically biases $\hat{\beta}_A$ toward the null. In an internal validation design, applying $p(A\mid W,C,D,Y)$ from the validation subset to units with missing $A$ requires the missing-at-random assumption $R \perp A \mid W, C, D, Y$, where $R$ is an indicator equal to $1$ when $A$ is observed and $0$ otherwise. This condition holds when validation units are sampled randomly or with sampling probabilities depending only on observed variables such as $W$, $C$, $D$, or $Y$. By contrast, when validation inclusion depends directly on unobserved $A$, the mechanism is missing not at random and standard imputation is biased without an explicit selection model or sensitivity analysis. Even under missing at random, estimating this full conditional distribution, including its variance, skewness, and covariate interactions, requires larger validation samples and denser joint support across the observed data than regression calibration. In return, when the validation subset supports such flexible modeling, direct imputation can accommodate differential measurement error and concurrent missing covariates.

To estimate $\beta_A$, proper multiple imputation creates $M$ completed datasets by first drawing imputation-model parameters from their posterior distribution and then sampling missing exposures from the implied conditional density. The outcome model is fitted to each completed dataset and the resulting $M$ estimates are averaged. Together with correct model specification, congeniality between the imputation model and the outcome analysis, meaning that both correspond to a common joint probability model, is sufficient for consistent point estimation and valid variance pooling~\citep{meng1994}. Although the pooled point estimator can remain consistent under some forms of uncongeniality even when Rubin's variance estimator is biased, model incompatibility can still distort point estimation. In particular, standard linear imputation models are generally incompatible with nonlinear outcome models, such as logistic or Cox proportional hazards regression, or with outcome models containing nonlinear exposure terms or exposure--covariate interactions, which can bias $\hat{\beta}_A$ even when the missing-at-random assumption holds. Substantive-model compatible imputation addresses this mismatch  when $Y \perp (W, D) \mid A, C$ by sampling missing exposures from a conditional density proportional to $p(Y\mid A,C)\,p(A\mid W,C,D)$, aligning the imputation distribution directly with the specified outcome model~\citep{bartlett2015}.

Extending multiple imputation to external validation or calibration studies is more restrictive, because $Y$ is absent from the external sample, preventing direct estimation of $p(A\mid W,C,D,Y)$. When an external validation sample records $A$, $W$, $C$, and $D$, assuming transportability of $p(A\mid W,C,D)$ and the joint condition $Y \perp (W, D) \mid A, C$ allows Bayes' rule to combine the transported exposure distribution with the main-study outcome model $p(Y\mid A,C)$~\citep{messer2008}. Because the resulting imputation distribution depends on unknown outcome parameters, implementation typically iterates between imputing missing exposures in the main study, imputing missing outcomes in the external sample, and updating the model parameters, with extensions accommodating heteroscedastic measurement error~\citep{guo2011}. If external calibration data also omit study covariates $C$, identifying the imputation model requires the stronger assumption that $W$ is independent of both $Y$ and $C$ given $A$. Under this condition, constrained chained-equations imputation enforces the implied parameter restrictions and extends to multiple mismeasured exposures and readings below limits of detection~\citep{yu2024}.

Uncertainty quantification in multiple imputation commonly relies on Rubin's combining rules, which add the average within-imputation variance across the $M$ fits to $(1+1/M)$ times the between-imputation variance of the estimated coefficients~\citep{rubin1987}. This variance estimator achieves nominal frequentist coverage when imputations are proper, the imputation and outcome models are congenial and correctly specified, and the complete-data variance estimator is consistent. However, Rubin's formula can be biased when those assumptions fail, and it can overestimate variance under external calibration when calibration units inform imputation but are excluded from the outcome fit. In such settings, or when the outcome estimator lacks a closed-form within-imputation variance, bootstrapping the observed data before applying multiple imputation in each resample consistently estimates the sampling variance of the multiple-imputation estimator, whereas imputing first and bootstrapping afterward generally fails under uncongeniality or misspecification~\citep{bartlett2020}.

\subsection{Likelihood and Bayesian Methods}\label{sec:me-likelihood}

Likelihood and Bayesian methods account for unobserved true exposures directly within a joint model of the outcome, the measured exposure, and the true exposure~\citep{richardson1993}. Consider participant $i$ with outcome $y_i$, reading $w_i$, covariates $c_i$ and $d_i$, and no reference measurement. Under the joint conditional independence $Y \perp (W, D) \mid A, C$, which extends nondifferential error to rule out direct dependence of $Y$ on $D$ given $A$ and $C$, and the assumption $W \perp C \mid A, D$, which holds automatically whenever $C \subseteq D$, the participant's observed-data likelihood contribution given $c_i$ and $d_i$ is
\begin{equation}
L_i(\phi)
= p(y_i, w_i \mid c_i, d_i; \phi)
= \int p(y_i \mid a, c_i; \phi_Y)\,
       p(w_i \mid a, d_i; \phi_W)\,
       p(a \mid c_i, d_i; \phi_A)\,da .
\label{eq:me-likelihood}
\end{equation}
Here $\phi = (\phi_Y, \phi_W, \phi_A)$ indexes the outcome, measurement, and exposure models, respectively, with $\beta_A$ included in $\phi_Y$, and conditioning on $(c_i, d_i)$ avoids modeling the marginal distribution of the observed covariates. For a Berkson assignment, one can condition on the assigned value $w_i$ together with $c_i$ and $d_i$ and average $p(y_i \mid a, c_i; \phi_Y)$ over $p(a \mid w_i, c_i, d_i; \phi_A)$. Because Equation~\eqref{eq:me-likelihood} integrates over the latent exposure distribution rather than substituting its conditional mean, full likelihood estimation remains consistent in nonlinear outcome models and achieves asymptotic efficiency when all submodels are correctly specified.

For independent participants, maximum likelihood estimates $\phi$ simultaneously by maximizing $\prod_i L_i(\phi)$, propagating uncertainty from $\phi_W$ and $\phi_A$ into $\beta_A$ in a single step. When a participant's true exposure $a_i$ is observed, $a$ is fixed at $a_i$ and no integration is needed. If replicate readings are independent given $A$ and $D$, each contributes a measurement term for the same $a$, while external validation samples can supply measurement or exposure factors under transportability. Evaluating the integral in Equation~\eqref{eq:me-likelihood} rarely admits a closed form in nonlinear models and typically requires numerical methods such as Gauss--Hermite quadrature combined with the expectation--maximization algorithm~\citep{higdon2001}. Without validation, replicates, external error information, or sufficiently strong model restrictions, the data generally cannot distinguish variation in true exposure from variation due to measurement error. When the joint model is identified, standard errors follow from the observed Fisher information matrix, although likelihood-ratio confidence intervals often outperform symmetric Wald intervals when measurement error is substantial or auxiliary data are limited~\citep{schafer1996}.

A Bayesian analysis places priors on $\phi$ and draws samples of $\phi$ and the latent exposures from their joint posterior, yielding point estimates and credible intervals for $\beta_A$ that automatically reflect uncertainty across all submodels. When the data provide little information about the error variance or the model is only partially identified, Bayesian inference can incorporate informative external priors, although the resulting posterior for $\beta_A$ remains sensitive to those priors even in large samples~\citep{gustafson2005}. Moreover, because a joint model uses the outcome to help infer each participant's exposure, a misspecified outcome model can distort the inferred exposures through feedback, especially when exposure data are sparse relative to health observations, and misspecification of the exposure or measurement model can likewise bias $\beta_A$~\citep{gryparis2009}. Modular Bayesian methods can cut feedback from the outcome model into the exposure and measurement submodels, preserving forward uncertainty propagation at the cost of lower efficiency. However, because naive cut implementations generally do not have the target cut distribution as their limiting distribution, valid inference requires specialized sampling algorithms~\citep{plummer2015}.

\section{Causal Effect Estimation with Error-Prone Exposures}\label{sec:me-causal}

\subsection{Target Exposure and Support for Causal Comparisons}\label{sec:causal-target-support}

Moving from the conditional regression parameter $\beta_A$ to a marginal causal contrast $\mu(a)-\mu(a')$ begins by defining the target intervention, including the population, time window, and individual or area scale at which $A$ would be set~\citep{edwards2017}. Any validation data used for error correction must measure the same exposure targeted by this intervention. For example, ambient monitoring stations can help validate residential outdoor concentrations, but outdoor concentration and personal exposure are distinct quantities~\citep{sheppard2012}. Using such monitors to study an intervention on annual personal exposure therefore requires an additional model linking the two.

Even when validation data match the target exposure, the study must support the exposure levels being compared. Positivity requires true exposures near both $a$ and $a'$ across all values in the support of the pre-exposure confounders $C$. Under classical error, added noise inflates the spread of $W$, so groups with different confounders can overlap in $W$ even when their true exposures $A$ do not. Because $A$ is unobserved in the main study, judging which exposure levels are supported across confounder groups requires validation data or a justified error model.

\subsection{Integrating Measurement Error Correction into Causal Inference}\label{sec:causal-exposure-info}

Standardization targets $\mu(a)$ by estimating the conditional mean outcome $m(a,c)=E(Y\mid A=a,C=c)$ and averaging predictions over $C$ as in Equation~\eqref{eq:standardization}. When the main study records only $W$, identifying $m(a,c)$ requires auxiliary measurement information that links $W$ to $A$. To estimate a continuous causal exposure--response curve for area-level air pollution and mortality, \citet{josey2023} proposed a Bayesian framework that jointly fits three components: a measurement error model calibrated with monitoring data, a generalized propensity score (GPS) model for the conditional distribution of true exposure given $C$, and a Bayesian additive regression trees (BART) outcome model. In this framework, the GPS model informs exposure imputation inside the joint sampler rather than serving as a final weighting or matching score, and conditioning on the outcome makes imputed exposures sensitive to outcome-model specification. Because tree-based predictions produce a nonsmooth curve, the authors subsequently apply local linear smoothing across posterior exposure draws to estimate a smooth marginal curve, combining within- and between-imputation variance as in multiple imputation.

A different route to confounding adjustment uses the exposure distribution to build groups that are comparable in $C$. Following this approach for prespecified exposure intervals $I_k$, \citet{wu2019} fitted a calibration model at validated monitoring locations, transported it to unvalidated areas, and categorized the calibrated exposures. To adjust for confounding through matching, weighting, or subclassification, this design relies on the categorical GPS, defined as $P(A\in I_k\mid C)$, which the authors estimated from the calibrated categories and paired with a modified bootstrap across all stages to account for uncertainty.

Categorizing calibrated exposures simplifies GPS estimation, but it discards variation within categories and can misclassify observations near a cutoff. Keeping exposure continuous avoids arbitrary cutoffs, yet it changes what the GPS requires from a category probability to the conditional density of true exposure given confounders, $f_{A\mid C}(a\mid c)$. When true exposure is observed, \citet{wu2024} estimate a continuous marginal exposure--response curve by matching each observation evaluated at a target exposure level $a$ to an observation with a similar GPS and an exposure close to $a$. But when $A$ is unobserved, regression calibration substitutes an estimate of the conditional mean $E(A\mid W,D)$ for $A$. Under the conditional-mean assumption in Section~\ref{sec:me-rc}, the law of total variance implies $\operatorname{Var}\{E(A\mid W,D)\mid C\} \le \operatorname{Var}(A\mid C)$, with strict inequality whenever residual exposure variation remains given $W$, $C$, and $D$. Consequently, the conditional density of calibrated exposures generally differs from $f_{A\mid C}(a\mid c)$, even when the calibration model is correctly specified, and this reduction in conditional variability may leave fewer suitable matches at extreme exposure levels. We examine how these discrepancies affect matching feasibility and estimation of the marginal exposure--response curve in Sections~\ref{sec:simulation} and~\ref{sec:results}.

Both regression calibration and multiple imputation reconstruct one or several plausible values of $A$ for each participant before estimating the causal effect. \citet{richardson2025} instead keep $W$ in place and adjust each participant's estimating-equation contribution directly using the measurement error variance. This adjusted contribution, termed a corrected score, is constructed so that its expectation over the error distribution of $W$ given $(A, C, Y)$ equals the estimating function evaluated at the true exposure $A$. Solving the resulting equations targets $\mu(a)$ or exposure contrasts without imputing or calibrating individual exposures. Under classical additive mean-zero Gaussian error independent of $(A, C, Y)$, the authors derive three corrected-score causal estimators: a parametric g-formula estimator based on an outcome model, an inverse probability weighting estimator paired with a marginal structural model, and a doubly robust estimator that combines outcome and propensity score models and remains consistent if either model is correctly specified, provided that the marginal structural model implied by the outcome model is correctly specified. When the error variance is known, standard errors follow from a sandwich variance estimator, with bias-corrected versions improving small-sample coverage, whereas estimating an unknown error variance from replicates or external data adds uncertainty that must be propagated through stacked estimating equations or resampling. 

Without individual validation data, \citet{huang2023} propose a nonparametric alternative for the continuous marginal exposure--response curve $\mu(a)$ under independent additive classical error with a known error distribution or replicate measurements. Their procedure expresses $\mu(a)$ as a weighted conditional expectation, estimates confounding weights nonparametrically through local generalized empirical likelihood embedded in deconvolution kernels, and constructs a deconvolution kernel estimator of the curve. Because residual bootstrap resampling performs poorly in this setting, pointwise inference relies on undersmoothing confidence intervals derived from an asymptotic linear expansion of the estimator. Table~\ref{tab:me-causal-methods} summarizes these four published procedures.

\begin{table}[!htbp]
\centering
\caption{Causal targets, measurement information, estimation, and uncertainty across four published measurement error correction procedures. BART denotes Bayesian additive regression trees, GPS the generalized propensity score, $W$ the recorded exposure, and $D$ the auxiliary measurement or exposure covariates.}
\label{tab:me-causal-methods}
\small
\renewcommand{\arraystretch}{1.14}
\begin{tabularx}{\linewidth}{@{}>{\raggedright\arraybackslash}p{2.2cm}*{4}{>{\raggedright\arraybackslash}X}@{}}
\toprule
Study & Causal target & Correction and confounding adjustment & Measurement information & Uncertainty for final effect \\
\midrule
\citet{josey2023} & Continuous marginal mortality curve for annual ZIP-code concentration & Joint Bayesian measurement error, GPS, and BART outcome models, then local linear smoothing & Ground monitors, grid-cell predictions, and a grid-to-ZIP-code exposure model & Pointwise within- plus between-imputation variance \\
\addlinespace
\citet{wu2019} & Contrasts between prespecified true exposure categories & Calibration, categorization, then category GPS for matching, weighting, or subclassification & Reference concentrations paired with $W$ and $D$, with calibration holding in the main study & Bootstrap of all stages, using a modified bootstrap for matching \\
\addlinespace
\citet{richardson2025} & Marginal mean $\mu(a)$ and contrasts between true exposure levels & Corrected-score g-formula, inverse probability weighting, or doubly robust estimation under a correctly specified implied marginal structural model & Classical Gaussian error with a known or estimated error variance & Sandwich variance when the error variance is known, with added uncertainty if estimated \\
\addlinespace
\citet{huang2023} & Continuous marginal exposure--response curve $\mu(a)$ & Nonparametric local empirical likelihood weighting with deconvolution kernel estimation & Independent additive classical error with known error distribution or replicate measurements & Pointwise undersmoothing intervals from asymptotic linear expansion \\
\bottomrule
\end{tabularx}
\end{table}

Choosing among these approaches therefore depends on whether a study targets category contrasts or a continuous curve, what auxiliary measurement information is available, and whether confounding adjustment relies on an outcome model, an exposure-density model, or both.

\subsection{Covariate Balance Diagnostics and Uncertainty Propagation}\label{sec:causal-diagnostics}

In GPS matching or weighting workflows, assessing covariate balance checks whether confounder distributions are comparable across exposure levels after adjustment, typically using weighted exposure--covariate correlations and standardized mean differences before outcome analysis. However, if $A$ is unobserved, these checks can be computed only for $W$ or calibrated exposures $\hat{A}=\widehat{E}(A\mid W,D)$, and apparent balance on a proxy does not guarantee balance on $A$. If the calibration model is misspecified, the adjusted sample can balance $C$ across $\hat{A}$ while the calibration residual $A-\hat{A}$ remains correlated with $C$, leaving confounding in $A$ undetected. Even under correct calibration, evaluating balance on compressed conditional means $\hat{A}$ or noisy readings $W$ assesses a proxy distribution rather than $A$ and can mask residual imbalance, especially in the exposure tails. Direct balance checks on $A$ are possible only in an internal validation subset, where smaller sample sizes make diagnostics noisier. Post-correction balance metrics should therefore serve as a necessary screening step rather than proof of confounding control, alongside goodness-of-fit diagnostics for the calibration or imputation model.

Combining measurement error correction with causal estimation also complicates uncertainty quantification, because confidence intervals must propagate variability across all stages while accommodating the inferential properties of the causal estimator. When regression calibration is paired with nearest-neighbor GPS matching with replacement, nonsmoothness makes the standard bootstrap inconsistent, even without measurement error~\citep{abadie2008}. Modified resampling schemes, such as the $m$-out-of-$n$ bootstrap, address this failure by refitting the calibration model, GPS model, and matching in each resample~\citep{wu2019,wu2024}, although sparse matches in the exposure tails can still lower interval yield or destabilize coverage. When multiple imputation is used with flexible outcome learners, post-imputation local smoothing, or propensity-based estimators, uncongeniality together with regularization or smoothing bias can cause Rubin's rules to produce miscalibrated intervals, extending the concerns in Section~\ref{sec:me-mi}. By contrast, corrected-score estimators avoid multi-stage calibration or imputation variability when the error variance is known, though uncertainty from estimating unknown error parameters must still be carried into the final causal interval.

\section{Simulation Design}\label{sec:simulation}

To assess the performance of measurement error correction in causal estimation and illustrate how these procedures operate in practice, we conducted a simulation study comparing two approaches grounded in Section~\ref{sec:me-causal}: regression calibration with continuous GPS matching and multiple imputation with BART. We considered an area-level environmental epidemiology setting motivated by research on outdoor air pollution and mortality. In each simulated dataset, the true exposure $A$ was the annual mean outdoor PM$_{2.5}$ concentration in $\mu\mathrm{g}/\mathrm{m}^3$ for each area, $W$ was an error-prone recorded exposure available for every area, and $Y$ was the area's death count. A simple random validation subset of areas also recorded reference measurements of $A$. For each approach, we compared the corrected estimator with a naive analysis that used $W$ as the exposure and an oracle analysis that used $A$ for every area. The subsections below specify the data-generating process, the simulation settings, the estimators, and the evaluation criteria.

\subsection{Data-Generating Process and Target Contrasts}\label{sec:sim-data}

Each simulated dataset had $n$ independent areas with $N_i=10{,}000$ residents. Three independent standard normal covariates $C_1$, $C_2$, and $C_3$ were generated for each area. The confounders were $C=(C_1,C_2)$, and the error-correction models could also use $C_3$ through $D=(C_1,C_2,C_3)$. Given $C$, the true exposure $A$ was normal with mean $7+0.2C_1+0.1C_2$ and variance 1.75 under a weaker exposure--confounder association, or with mean $7+0.8C_1+0.4C_2$ and variance 1.0 under a stronger association. Both choices give $A$ a marginal mean of 7 and a marginal variance of 1.8. Under the stronger association, less exposure variation remains at a given confounder level, which reduces exposure overlap across confounder groups.

At a set exposure $a$, the death count $Y_i(a)$ in area $i$ was Poisson with mean $N_i r_i(a)$, where
\begin{equation}
\log r_i(a)=\log(0.01)+f(a)+0.2(C_{1i}+C_{2i})+b\,C_{1i}^2,\qquad b\in\{0,0.1\}.\label{eq:sim-rate}
\end{equation}
Here $\log(0.01)$ sets a baseline mortality rate of 0.01 at $a=7$ and $C_{1i}=C_{2i}=0$, corresponding to an expected 100 deaths per 10,000 residents. The term $0.2(C_{1i}+C_{2i})$ specifies linear confounding effects of $C_1$ and $C_2$ on log mortality, and $b\,C_{1i}^2$ introduces an optional nonlinear effect of $C_1$ that is absent when $b=0$ and present when $b=0.1$. The exposure--response function $f(a)$, centered so that $f(7)=0$, was either linear on the log scale, $f(a)=0.05(a-7)$, or curved,
\begin{equation*}
f(a)=0.09\,\frac{h(a)-h(7)}{h(7.7)-h(5.9)},\qquad h(a)=0.25(a-8)-0.75\cos\{\pi(a-6)/4\}.
\end{equation*}
This rescaled cosine form produces a smooth curve that is increasing and convex over the evaluation range  from 5.9 to 7.7~$\mu\mathrm{g}/\mathrm{m}^3$, while matching the log-linear curve at $f(7)=0$ and in the overall change $f(7.7)-f(5.9)=0.09$. Outside this range, the curve is not globally monotone and decreases for exposure between approximately 2.6 and 5.4~$\mu\mathrm{g}/\mathrm{m}^3$.

Let $\mu(a)=E\{Y_i(a)/N_i\}$ be the population mean mortality rate if every area had exposure $a$. The two target contrasts were
\begin{align*}
\theta&=\log\mu(7.7)-\log\mu(5.9),\\
\Delta&=\log\mu(6.8)-\tfrac{1}{2}\{\log\mu(5.9)+\log\mu(7.7)\}.
\end{align*}

We evaluated the exposure--response curve at three equally spaced levels of $A$, 5.9, 6.8, and 7.7~$\mu\mathrm{g}/\mathrm{m}^3$. These three interior levels avoid sparse tails while providing enough width to separate overall magnitude from curvature. Because measurement error can flatten nonlinear exposure--response curves as well as attenuate overall slopes, we assessed both magnitude and shape. Specifically, $\theta$ measures the total change in log mean mortality across the interval, and $\Delta$ captures curvature by comparing the midpoint log rate at 6.8~$\mu\mathrm{g}/\mathrm{m}^3$ with the average of the two endpoints. Since $\mu(a)=E\{r_i(a)\}$ and $a$ does not interact with $C_i$ in Equation~\eqref{eq:sim-rate}, $\log\mu(a)$ equals $f(a)$ plus a constant that does not depend on $a$. Consequently, $\theta=f(7.7)-f(5.9)$ and $\Delta=f(6.8)-\tfrac{1}{2}\{f(5.9)+f(7.7)\}$. Both response shapes therefore yield $\theta=0.09$, while the midpoint contrast is $\Delta=0$ for the log-linear shape and $\Delta\approx-0.0128$ for the curved shape.

Every area recorded $W$, $C_1$, $C_2$, $C_3$, and $Y$, with $A$ additionally observed in the validation subset. Unless stated otherwise, the error was classical, $W=A+U$, where $U$ was normal error with mean zero and constant variance, independent of $A$ and the covariates. We controlled the magnitude of measurement error through the conditional reliability, defined as the squared conditional correlation
\begin{equation*}
\rho^2=\operatorname{Corr}^2(A,W\mid C)=\frac{\operatorname{Var}(A\mid C)}{\operatorname{Var}(A\mid C)+\operatorname{Var}(U)}.
\end{equation*}
Because $\operatorname{Var}(A\mid C)$ differed between the weaker and stronger exposure--confounder associations, $\operatorname{Var}(U)$ was set separately for each association level to achieve the same target $\rho^2$. For example, $\rho^2=0.5$ corresponded to $\operatorname{Var}(U)=1.75$ under the weaker association and $\operatorname{Var}(U)=1.0$ under the stronger association. Measurement errors were independent across areas, with no spatial correlation.

\subsection{Simulation Scenarios}\label{sec:sim-settings}

To evaluate how the estimators perform across realistic data structures, we started from a benchmark setting for each exposure--response shape and structured the simulation around four main comparisons, generating 500 datasets for each parameter combination. In the benchmark setting, each dataset had 1,000 areas with 100 randomly selected for validation, classical error with constant variance and conditional reliability $\rho^2=0.5$, the weaker exposure--confounder association, and $b=0$, which means there is no quadratic confounder term in Equation~\eqref{eq:sim-rate}. Table~\ref{tab:sim-settings} summarizes the four comparisons built around this benchmark, and Supplementary Table~S1 lists every individual parameter combination.

\begin{table}[!htbp]
\centering
\caption{Main simulation comparisons built around the benchmark setting. Every comparison is evaluated under both the log-linear and curved exposure--response shapes, with 500 simulated datasets per parameter combination. The benchmark uses $n=1{,}000$ areas with 100 validated, classical constant-variance error with $\rho^2=0.5$, the weaker exposure--confounder association, and $b=0$.}
\label{tab:sim-settings}
\small
\renewcommand{\arraystretch}{1.14}
\begin{tabularx}{\linewidth}{@{}>{\raggedright\arraybackslash}p{3.4cm}>{\raggedright\arraybackslash}X>{\raggedright\arraybackslash}p{4.6cm}@{}}
\toprule
Comparison & Variation from benchmark & Main question \\
\midrule
Reliability and exposure--confounder association & Cross $\rho^2\in\{0.5,0.8\}$, weaker or stronger exposure--confounder association, and $b\in\{0,0.1\}$ & How error magnitude, exposure--confounder association, and nonlinear confounding affect correction \\
\addlinespace
Error mechanism & Replace classical error with Berkson error $A=W+U_B$ at $\operatorname{Var}(W\mid C)=\operatorname{Var}(U_B)=0.875$, matching $\rho^2=0.5$ & How Berkson error compares with classical error at the same reliability \\
\addlinespace
Measurement model misspecification & Add $C_1^2$ to $W$, or set $\operatorname{Var}(U\mid C_3)=1.75\exp(C_3-1/2)$ while fitting default models & How sensitive correction is to misspecified error mean or variance \\
\addlinespace
Sample and validation size & Vary $n\in\{500,1{,}000,2{,}000\}$ at 10\% validated, or expand validation from 100 to 300 at $n=1{,}000$ & Whether larger total samples or larger validation subsets improve accuracy more \\
\bottomrule
\end{tabularx}
\end{table}

In the Berkson comparison, we generated true exposure as $A=W+U_B$, where $W$ given $C$ was normal with the benchmark conditional mean of $A$ given $C$ and variance 0.875, and $U_B$ was normal with mean zero and variance 0.875, independent of $W$ and $D$. This construction preserves both the conditional distribution of $A$ given $C$ and the conditional reliability $\rho^2=0.875/1.75=0.5$. Under measurement model misspecification, the shifted-mean scenario generated $W=A+C_1^2+U$ and analyzed the same simulated datasets both with and without $C_1^2$ in the error-correction models described in Section~\ref{sec:sim-methods}. The heteroscedastic scenario set $\operatorname{Var}(U\mid C_3)=1.75\exp(C_3-1/2)$, preserving the benchmark marginal error variance of 1.75 while fitting both correction procedures under their default constant-variance assumption.

In the sample and validation size comparisons, total sample size varied across 500, 1,000, and 2,000 areas at a fixed 10\% validation fraction, yielding 50, 100, and 200 validated areas, respectively. To isolate the effect of validation size at $n=1{,}000$, we retained the same 1,000 simulated areas in each simulated dataset and expanded the validation subset from 100 to 300 areas. We also included two additional checks for each response shape with all other parameters held at the benchmark: one tripling $f(a)$ in Equation~\eqref{eq:sim-rate} to assess performance under a stronger exposure signal, and one setting $W=A$ as a zero-error verification that the naive estimators reproduced their oracle counterparts. Within each of the 500 simulated datasets, settings that differed only in the exposure--response shape or $b$ shared the same simulated covariates, exposures, and validation subsets. Settings and results for these four additional scenarios are provided alongside the primary scenarios in Supplementary Tables~S1 and~S2, respectively.

\subsection{Estimation Methods}\label{sec:sim-methods}

The first approach combined regression calibration~\citep{wu2019} with continuous GPS matching~\citep{wu2024}, allowing exposure error correction to target a continuous exposure--response curve without categorizing exposure. In the corrected version, denoted RC-GPS, we fitted a least-squares regression of $A$ on $W$ and $D$ in the validation subset and used its predicted values $\hat{A}$ as the exposure for every area, including validated areas. The corresponding naive and oracle analyses, denoted Naive-GPS and Oracle-GPS, replaced $\hat{A}$ with $W$ and $A$, respectively. Writing $X\in\{\hat{A},W,A\}$ for the exposure used in a given version, we estimated the GPS $f_{X\mid C}(x\mid c)$ with a Gaussian model whose mean was fitted by boosted regression trees. Following \citet{wu2024}, we performed matching across an evenly spaced grid of exposure levels $x$. At each grid level $x$, we matched each area $i$ to an observed area $j$ whose exposure $X_j$ lay within a prespecified maximum distance of $x$, choosing the match that minimized a weighted combination of $|X_j-x|$ and $|\hat{f}_{X\mid C}(X_j\mid C_j)-\hat{f}_{X\mid C}(x\mid C_i)|$. The same observed area could be selected as a match for multiple areas. We evaluated candidate matching designs across prespecified values of the maximum exposure distance, the distance weight, and the number of boosted trees. To be retained, a design had to match every area at 5.9, 6.8, and 7.7~$\mu\mathrm{g}/\mathrm{m}^3$, achieve an effective sample size of at least five for both matching and local smoothing at each of those levels, and support local linear smoothing there. We then weighted each observed area by how often it was selected as a match to evaluate covariate balance across $C_1$, $C_2$, and $C_1^2$. Using these weights, we required two criteria: an average absolute correlation with $X$ below 0.10 across the matched sample, and an average absolute standardized mean difference below 0.20 between each quintile of $X$ and the other four quintiles combined. Among designs meeting all criteria, we selected the one with the lowest average absolute weighted correlation. If no design met all criteria, no matching estimate was reported. For the selected design, we smoothed the matched mortality rates across $X$ using local linear regression with bandwidth 0.30 and computed $\theta$ and $\Delta$ from the fitted rates at the three evaluation levels.

The second approach adapted the multiple imputation and BART procedure of \citet{josey2023}, denoted MI-BART, to our single-scale area-level setting. We fitted Gaussian models for $A\mid C$ and $W\mid A,D$, estimating the slope on $A$ in $E(W\mid A,D)$ rather than fixing it at one. Because $(A,W)\mid D$ is jointly normal, estimating this slope keeps the measurement model for $W\mid A,D$ correctly specified under the Berkson scenario as well. For the outcome, a Gaussian BART working model related the observed death rate $Y_i/N_i$ to exposure and $C_i$, even though death counts were generated as Poisson. In each posterior draw, unobserved exposures in unvalidated areas were drawn from the conditional posterior of $A_i\mid W_i,D_i,Y_i$ implied by the models for $A\mid C$, $W\mid A,D$, and the BART outcome model, while validated areas retained their observed $A_i$. Within each draw, let $\hat{m}(a,c)$ denote the BART prediction of the death rate at exposure $a$ and covariates $c$, and let $A_i^*$ denote area $i$'s imputed or observed exposure. For each area $i$, we formed the covariate-adjusted rate $n^{-1}\sum_{k=1}^n \hat{m}(A_i^*, C_k) + \{Y_i/N_i - \hat{m}(A_i^*, C_i)\}$ and smoothed these values across $A_i^*$ by local linear regression with bandwidth 0.50 to obtain estimated rates at the three evaluation levels, yielding one estimate of $\theta$ and $\Delta$ per draw. We fixed this BART smoothing bandwidth at 0.50 after a preliminary check across values from 0.30 to 0.80 showed limited RMSE gains above 0.50 and degraded curvature bias and coverage at 0.80, while retaining 0.30 for GPS smoothing, so bandwidth choice also contributes to differences between the two workflows. Using the same outcome model and smoothing step with exposure fixed at $W$ or $A$ gave the naive and oracle versions, denoted Naive-BART and Oracle-BART. All BART analyses used 50 trees. Because Naive-BART and Oracle-BART conditioned on a fixed exposure, they retained 200 consecutive draws after 300 burn-in iterations. In contrast, MI-BART sampled unobserved true exposures jointly with model parameters, so we ran 11,000 iterations, discarding the first 1,000 as burn-in and retaining every tenth draw from the remaining 10,000 iterations to obtain 1,000 posterior draws.

Within each approach, comparing the corrected, naive, and oracle versions isolates the effect of exposure measurement error and its correction under a fixed causal estimator. Comparing RC-GPS with MI-BART instead evaluates two complete procedures that differ in both exposure correction and causal estimation, so differences between them cannot be attributed to either step alone.

\subsection{Performance Measures and Interval Construction}\label{sec:sim-performance}

In each setting, all applicable methods were applied to the same 500 simulated datasets. Point-estimate availability was the proportion of datasets that produced a point estimate. Bias and root mean squared error (RMSE) were computed across datasets with a reported estimate, and pairwise differences between methods used only datasets in which both methods produced an estimate. Nominal 95\% confidence intervals were summarized by three proportions. Interval yield was the proportion of the 500 datasets that produced an interval. Conditional coverage was the proportion of produced intervals that contained the true contrast. Overall coverage was the proportion of all 500 datasets that both produced an interval and contained the truth, reflecting yield and conditional coverage together.

For the GPS-based estimators, we constructed 95\% confidence intervals using an $m$-out-of-$n$ bootstrap adapted from Supplement~S.5 of \citet{wu2024}, which draws smaller resamples of size $m<n$, since the standard bootstrap is inconsistent for matching~\citep{abadie2008}. Whenever the full-sample match passed the support and balance criteria, we drew 100 bootstrap resamples of $m=\lfloor 4\sqrt{n}\rfloor$ areas with replacement from all $n$ areas without stratifying by validation status. In each resample, we refitted the GPS and matching using the matching settings chosen in the full sample, so the resulting intervals do not reflect uncertainty from design selection. For RC-GPS, we also refitted the calibration regression so that uncertainty in the calibration step was reflected in the variance. Multiplying the variance across resamples by $m/n$ gave the bootstrap variance used to form a normal-approximation 95\% confidence interval. We reported an interval only when at least 80 of the 100 resamples yielded a valid estimate for that contrast, without excluding resamples based on covariate balance. Removing this 80-resample requirement gave nearly identical interval results, as shown in Supplementary Table~S4.

For the BART-based estimators, each posterior draw yielded a contrast estimate and a within-draw sampling variance, obtained by summing the outer products of area-level smoothing and standardization contributions across the three evaluation levels and applying the delta method to the resulting covariance matrix. We averaged the estimates across draws and combined the average within-draw variance with the between-draw variance using Rubin's combining rule to form 95\% intervals. In MI-BART, the between-draw variance also captures uncertainty about the unobserved exposures $A$ in unvalidated areas.

\section{Simulation Results}\label{sec:results}

We present the simulation results across the four main comparisons in Table~\ref{tab:sim-settings}, focusing on the endpoint contrast $\theta=0.09$ and the midpoint curvature contrast $\Delta$, which equals $0$ under the log-linear response and approximately $-0.0128$ under the curved response. Complete performance summaries for every parameter combination, including the additional checks with tripled exposure effect and zero error, are reported in Supplementary Table~S2, and paired method comparisons on datasets where both methods produced an estimate appear in Supplementary Table~S3.

\subsection{Reliability and Exposure--Confounder Association}\label{sec:results-reliability}

\begin{figure}[!htbp]
\centering
  \includegraphics[width=\textwidth]{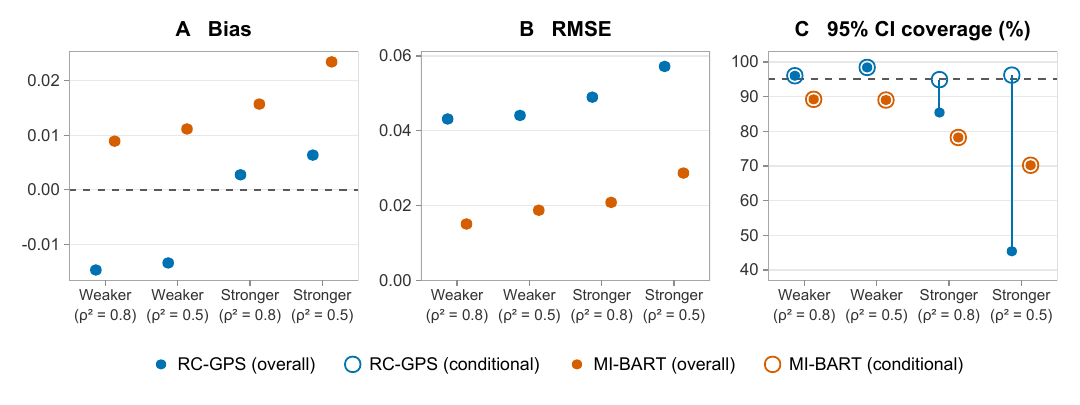}
\caption{Bias, RMSE, and 95\% confidence interval coverage for $\theta$ across exposure--confounder association and conditional reliability $\rho^2$ under the log-linear response with $b=0$. Bias and RMSE are computed over datasets with a point estimate, which numbered 450 at $\rho^2=0.8$ and 236 at $\rho^2=0.5$ out of 500 for RC-GPS under the stronger association, and 500 in all other settings. In panel~C, filled circles show overall coverage across all 500 datasets, and open circles show conditional coverage among reported intervals, coinciding with filled circles whenever interval yield is 100\%. Point-estimate availability equaled interval yield in all four settings, and paired comparisons appear in Panel~B of Supplementary Table~S3.}
\label{fig:sim-reliability}
\end{figure}

Figure~\ref{fig:sim-reliability} summarizes estimation accuracy and 95\% confidence interval performance for $\theta$ across exposure--confounder association and conditional reliability under the log-linear response with $b=0$. Across all four settings, MI-BART achieved lower RMSE than RC-GPS, a pattern that held on datasets in which both methods produced a valid point estimate in Panel~B of Supplementary Table~S3. But the two workflows failed in distinct ways as confounding strengthened and reliability declined. For RC-GPS, conditional coverage remained near or above 95\% whenever matching succeeded, but interval yield dropped to 47.2\% under the stronger association at $\rho^2=0.5$, pulling overall coverage down to 45.4\%. Under Gaussian classical error, the population calibrated exposure has conditional variance $\rho^2\operatorname{Var}(A\mid C)$, which compresses exposure spread and leaves fewer comparable areas for matching. In contrast, MI-BART produced intervals in every dataset, while growing positive bias under stronger confounding and lower reliability reduced its coverage from 89.2\% to 70.2\%. By comparison, Oracle-GPS maintained 99.0\% yield and Oracle-BART stayed at 95.0\% coverage even under the stronger association, indicating that both failures stemmed from exposure measurement error and its correction rather than from the underlying causal estimators alone.

Additional settings in Supplementary Table~S2 reinforce these patterns. Adding the quadratic confounder term $b=0.1$ changed bias and coverage little for either correction workflow under the weaker association, although it increased RMSE for RC-GPS from 0.0441 to 0.0535 at $\rho^2=0.5$ and similarly for Oracle-GPS from 0.0423 to 0.0517. Under the stronger association at $\rho^2=0.5$, RC-GPS yield remained 47.2\% because matching precedes outcome modeling, whereas MI-BART bias fell and coverage improved to 81.8\%. Curved-response estimates of $\theta$ showed the same trends across reliability, association strength, and $b$. For the midpoint contrast $\Delta$ at $b=0$, MI-BART maintained low bias and 92.8\% to 96.4\% coverage across all four settings under both shapes, while RC-GPS showed the same yield-driven coverage drop. Under the curved response, lower reliability increased RC-GPS attenuation of $\Delta$ under the weaker association, but under the stronger association RC-GPS and Oracle-GPS had comparable curvature bias, indicating that substantial bias persisted even with true exposures.

\subsection{Error Mechanism}\label{sec:results-mechanism}

At matched conditional reliability $\rho^2=0.5$ and the same conditional distribution of $A$ given $C$, Table~\ref{tab:sim-mechanism} compares all six estimators under classical and Berkson error across both exposure--response shapes.

\begin{table}[!htbp]
\centering
\small
\caption{Performance of all six estimators under classical and Berkson error at conditional reliability $\rho^2=0.5$, with $n=1{,}000$, 100 validated areas, the weaker exposure--confounder association, and $b=0$. Overall cov.\ denotes overall 95\% confidence interval coverage across all 500 datasets. Every entry uses all 500 datasets except classical Naive-GPS, which achieved 92.0\% interval yield in 460 datasets for both response shapes, with conditional coverage of 73.5\%, 72.2\%, and 86.5\% across the three panels.}
\label{tab:sim-mechanism}
\begin{tabular}{lcccccc}
\toprule
 & \multicolumn{3}{c}{Classical error} & \multicolumn{3}{c}{Berkson error} \\
\cmidrule(lr){2-4}\cmidrule(lr){5-7}
Method & Bias & RMSE & Overall cov.\ (\%) & Bias & RMSE & Overall cov.\ (\%) \\
\midrule
\multicolumn{7}{@{}l}{\textit{Log-linear response, $\theta=0.09$}} \\
Naive-GPS   & $-0.0670$ & 0.0837 & 67.6 & $-0.0156$ & 0.0439 & 91.2 \\
RC-GPS      & $-0.0134$ & 0.0441 & 98.4 & $-0.0141$ & 0.0451 & 98.0 \\
Oracle-GPS  & $-0.0153$ & 0.0423 & 93.2 & $-0.0151$ & 0.0410 & 93.8 \\
Naive-BART  & $-0.0442$ & 0.0452 &  0.6 & $0.0007$  & 0.0089 & 94.6 \\
MI-BART     & $0.0112$  & 0.0188 & 89.0 & $0.0099$  & 0.0181 & 88.6 \\
Oracle-BART & $0.0009$  & 0.0080 & 94.2 & $0.0008$  & 0.0079 & 94.4 \\
\addlinespace
\multicolumn{7}{@{}l}{\textit{Curved response, $\theta=0.09$}} \\
Naive-GPS   & $-0.0687$ & 0.0849 & 66.4 & $-0.0272$ & 0.0488 & 89.4 \\
RC-GPS      & $-0.0261$ & 0.0491 & 97.8 & $-0.0262$ & 0.0497 & 97.6 \\
Oracle-GPS  & $-0.0165$ & 0.0427 & 92.8 & $-0.0163$ & 0.0415 & 93.6 \\
Naive-BART  & $-0.0460$ & 0.0469 &  0.4 & $-0.0110$ & 0.0140 & 77.0 \\
MI-BART     & $0.0042$  & 0.0157 & 93.0 & $0.0029$  & 0.0156 & 93.6 \\
Oracle-BART & $-0.0019$ & 0.0081 & 93.8 & $-0.0020$ & 0.0080 & 93.6 \\
\addlinespace
\multicolumn{7}{@{}l}{\textit{Curved response, $\Delta\approx -0.0128$}} \\
Naive-GPS   & $0.0147$  & 0.0523 & 79.6 & $0.0042$  & 0.0356 & 89.0 \\
RC-GPS      & $0.0080$  & 0.0357 & 95.4 & $0.0062$  & 0.0361 & 94.4 \\
Oracle-GPS  & $-0.0003$ & 0.0371 & 89.2 & $0.0007$  & 0.0378 & 88.0 \\
Naive-BART  & $0.0105$  & 0.0117 & 48.0 & $0.0032$  & 0.0060 & 88.6 \\
MI-BART     & $0.0007$  & 0.0098 & 96.0 & $0.0006$  & 0.0094 & 95.2 \\
Oracle-BART & $0.0007$  & 0.0043 & 96.2 & $0.0008$  & 0.0046 & 93.4 \\
\bottomrule
\end{tabular}
\end{table}

Under classical error, both naive estimators severely attenuated $\theta$, collapsing Naive-BART coverage below 1\% for both response shapes. Both correction workflows removed most of this attenuation. Under the log-linear response, RC-GPS bias was close to Oracle-GPS, which itself underestimated $\theta$ by about 17\%, but under the curved response RC-GPS retained larger negative bias than Oracle-GPS. MI-BART achieved much lower RMSE under both shapes, though it carried a positive bias of about 12\% of $\theta$ under the log-linear response where Oracle-BART was nearly unbiased. Under Berkson error, the pattern depended on curve shape. For the log-linear response, independent homoscedastic Berkson error preserves log-rate contrasts between exposure levels, so both naive estimators already matched their oracle counterparts. In that setting, correction offered no accuracy gain, and MI-BART roughly doubled the RMSE of Naive-BART and lowered coverage. Under the curved response, Berkson error attenuated Naive-BART estimates of $\theta$ and lowered coverage to 77.0\%, whereas MI-BART reduced bias and restored near-nominal coverage at a slightly higher RMSE than Naive-BART.

The midpoint contrast $\Delta$ under the curved response sharpened the distinction between conditional-mean substitution and full-distribution imputation. Under classical error, both naive estimators substantially flattened or reversed the curvature, and even after calibration, RC-GPS still attenuated $\Delta$ toward zero relative to Oracle-GPS while maintaining coverage through intervals nearly four times wider than those of MI-BART, as shown in Supplementary Table~S2. Consistent with this pattern, replacing $A$ with its conditional mean leaves residual Berkson-like variation around the calibrated exposure, and averaging over that residual variation can distort nonlinear exposure--response relationships, attenuating curvature in our simulation settings. This limitation was also visible for RC-GPS under true Berkson error. In contrast, MI-BART recovered $\Delta$ accurately under both error mechanisms by sampling from the conditional distribution of $A$.

\subsection{Measurement Model Misspecification}\label{sec:results-misspecification}

\begin{figure}[!htbp]
\centering
  \includegraphics[width=\textwidth]{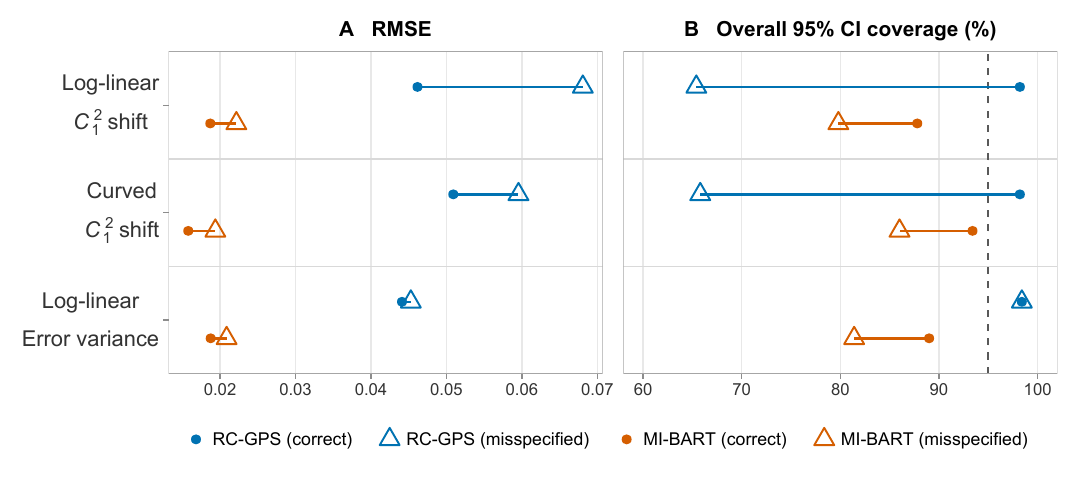}
\caption{RMSE and overall 95\% confidence interval coverage for $\theta$ under measurement model misspecification, with $n=1{,}000$, 100 validated areas, the weaker exposure--confounder association, and $b=0$. Top and middle rows compare fits omitting versus including $C_1^2$ when $W=A+C_1^2+U$, and the bottom row compares constant versus $C_3$-dependent error variance under default constant-variance models. Filled circles denote correctly specified fits and open triangles denote misspecified fits. In the bottom row, filled circles show the homoscedastic benchmark rather than a variance-correct fit to the heteroscedastic data. Interval yield was 100\% in all settings except misspecified RC-GPS under the $C_1^2$ shift, where yield fell to 67.0\% with conditional coverage at 97.6\% and 98.2\%, and heteroscedastic RC-GPS, where yield was 99.8\%.}
\label{fig:sim-misspecification}
\end{figure}

Measurement model misspecification degraded the two workflows through distinct pathways, as shown in Figure~\ref{fig:sim-misspecification}. When the recorded exposure followed $W=A+C_1^2+U$, omitting $C_1^2$ dropped RC-GPS interval yield to 67.0\%, pulling overall coverage down to 65.4\% under the log-linear response and 65.8\% under the curved response despite high conditional coverage. Including $C_1^2$ restored full yield, lifted overall coverage back to 98.2\% under both shapes, and lowered RMSE, a pattern confirmed on the 335 datasets where both fits produced an estimate in Supplementary Table~S3. For the curved response, omitting $C_1^2$ resulted in smaller bias, likely because the positive shift from the omitted term offset the downward attenuation of RC-GPS. MI-BART produced intervals in every dataset under both specifications, and including $C_1^2$ lowered bias and RMSE while improving coverage for both shapes. For the curved midpoint contrast $\Delta$, including $C_1^2$ similarly reduced MI-BART bias and restored RC-GPS overall coverage from 64.6\% to 95.2\%.

Unmodeled heteroscedasticity degraded MI-BART coverage more noticeably than RC-GPS. Relative to the homoscedastic benchmark under the log-linear response, $C_3$-dependent heteroscedastic error analyzed with the default constant-variance model reduced MI-BART coverage from 89.0\% to 81.4\% alongside higher bias and RMSE, likely reflecting its reliance on a homoscedastic Gaussian likelihood for $W\mid A,D$ when weighting the recorded exposure against the outcome during imputation. Despite misspecification of the conditional calibration mean induced by heteroscedastic measurement error, RC-GPS exhibited relatively stable RMSE and coverage in this setting, although its bias changed in magnitude and direction. Under the curved response, heteroscedasticity caused a smaller drop in MI-BART coverage for $\theta$ and had minimal impact on $\Delta$ for either workflow.

\subsection{Sample Size and Validation Size}\label{sec:results-size}

\begin{figure}[!htbp]
\centering
  \includegraphics[width=\textwidth]{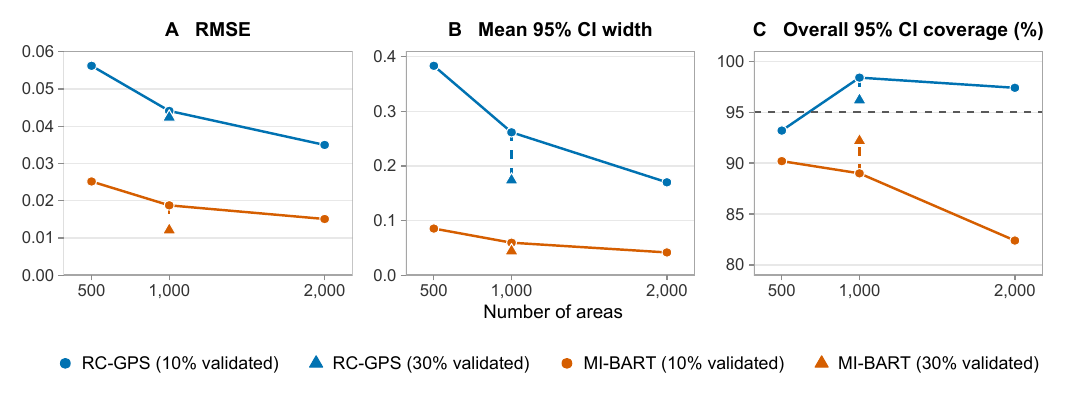}
\caption{RMSE, mean 95\% confidence interval width, and overall 95\% confidence interval coverage for $\theta$ across total sample sizes and validation sizes under the log-linear benchmark, with $\rho^2=0.5$, the weaker exposure--confounder association, and $b=0$. Circles connected by solid lines vary total sample size across 500, 1,000, and 2,000 areas at 10\% validated, and triangles at $n=1{,}000$ show expanding the validation subset from 100 to 300 areas within the same 1,000 areas. All settings achieved 100\% interval yield except RC-GPS at $n=500$, which produced 472 point estimates and 469 intervals, giving 93.8\% yield and 99.4\% conditional coverage.}
\label{fig:sim-size}
\end{figure}

Under the log-linear benchmark, enlarging the total sample from 500 to 2,000 areas at a fixed 10\% validation fraction affected the two workflows differently. In Figure~\ref{fig:sim-size}, RC-GPS showed steadily decreasing RMSE and mean interval width with sample size, while overall coverage rose from 93.2\% to conservative levels of 98.4\% at $n=1{,}000$ and 97.4\% at $n=2{,}000$ as interval yield reached 100\%, with intervals substantially wider than those of Oracle-GPS, averaging 0.262 versus 0.153 at $n=1{,}000$. For MI-BART, RMSE likewise declined as intervals narrowed by half, but its positive bias shifted only from $0.0119$ to $0.0103$. Because that residual bias persisted while intervals shrank, MI-BART coverage fell from 90.2\% to 82.4\%, whereas Oracle-BART maintained 94.0\% coverage at $n=2{,}000$. 

Expanding the validation subset from 100 to 300 areas within the same 1,000 areas produced the opposite pattern of gains. With 30\% of true exposures observed, MI-BART bias dropped from $0.0112$ to $0.0031$, lowering RMSE and raising coverage from 89.0\% to 92.2\%. For RC-GPS, expanding the validation subset barely changed point-estimate RMSE, suggesting that greater calibration precision alone offers limited point-estimation gains here, though it substantially narrowed bootstrap interval width. This reduction in interval width may partly reflect improved estimation of sampling variability, given the conservative standard errors observed with smaller validation samples. Under the curved response, enlarging the total sample reduced RMSE for $\theta$ and $\Delta$ under both workflows, whereas expanding the validation subset from 100 to 300 areas lowered RMSE mainly for MI-BART. Across all four settings, MI-BART maintained 92.2\% to 96.0\% coverage for both contrasts, reflecting small bias for $\Delta$ and smaller bias for $\theta$ than under the log-linear response. Which design is preferable in practice depends on the relative cost of enrolling additional areas versus collecting reference exposure measurements, which this simulation does not specify.

\section{Discussion}\label{sec:discussion}

This review highlights the importance of aligning measurement error correction with the planned causal analysis and study design. A correction method that performs well for a conventional regression parameter may not provide the exposure information required for causal effect estimation. Our simulation study further illustrates how the interaction between measurement error correction and confounding adjustment can affect estimation accuracy, uncertainty quantification, and the feasibility of causal estimation. In particular, satisfactory interval coverage may mask difficulties in obtaining estimates, while increasing the study sample size may improve precision without adequately reducing bias. These findings underscore the importance of considering both the analytical approach and the validation study design when planning environmental epidemiological studies.

\begin{figure}[!htbp]
\centering
  \includegraphics[width=\textwidth]{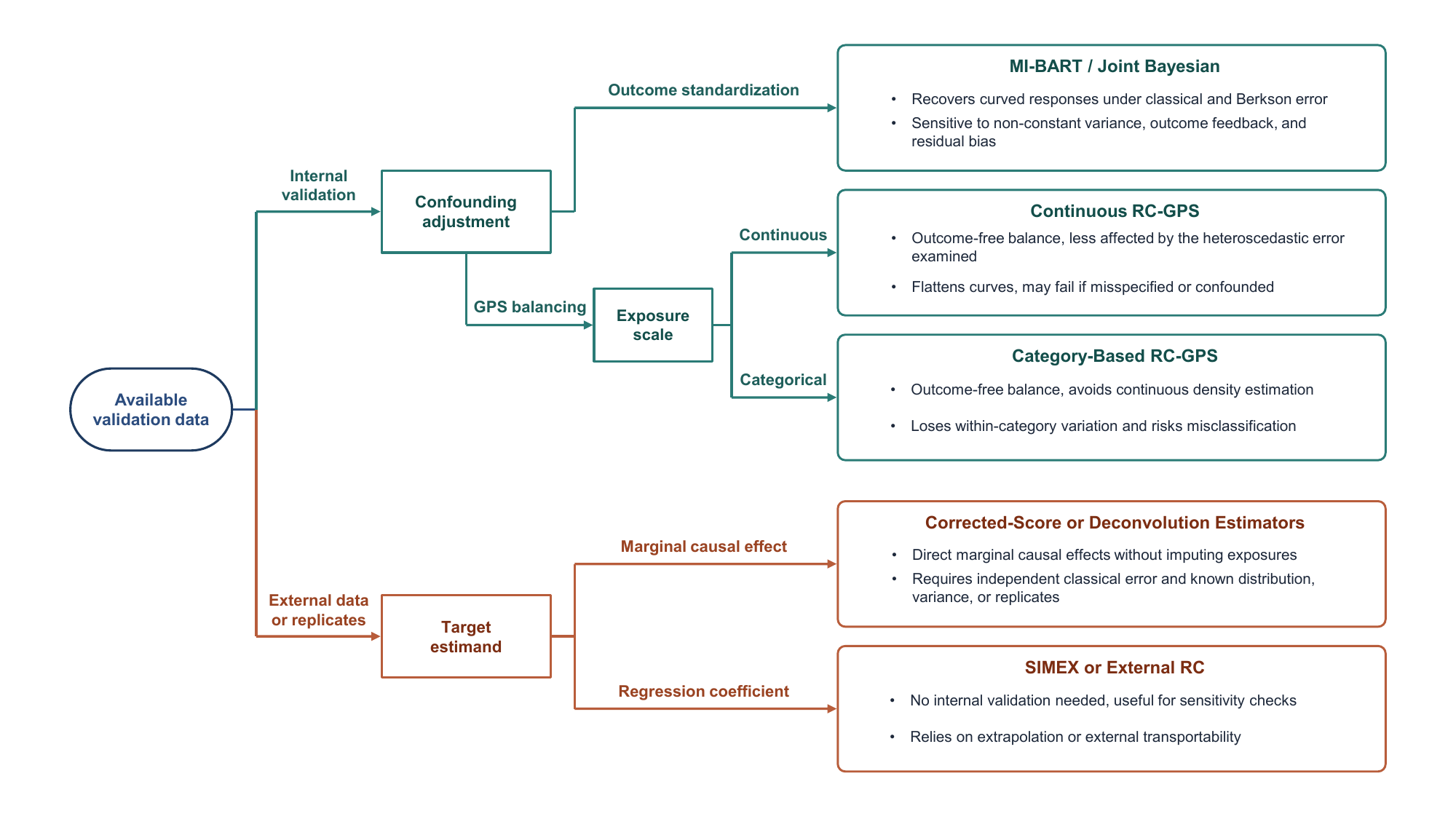}
\caption{Decision framework for selecting measurement error correction workflows in causal inference with environmental exposures, with primary strengths and key limitations identified in the review and simulation study. The visual design of this figure was developed with assistance from Gemini 4 Neon, and the final figure was created by the authors in Microsoft PowerPoint. The authors verified its originality and accuracy, confirmed the applicable terms of use and publication rights, and take full responsibility for its content.}
\label{fig:decision-tree}
\end{figure}

Figure~\ref{fig:decision-tree} organizes these methodological and empirical findings into a practical workflow guide anchored on what auxiliary measurement data a study holds, complementing the feature comparison in Tables~\ref{tab:me-methods} and~\ref{tab:me-causal-methods}. When suitable validation data are available and estimation of nonlinear exposure--response relationships is of interest, multiple imputation and joint Bayesian approaches provide flexible alternatives to conditional mean substitution, provided that the exposure and measurement models are adequately specified and checked for heteroscedasticity. Where researchers prefer design-stage balancing through continuous GPS matching~\citep{wu2024} or categorical GPS matching~\citep{wu2019}, they should check post-calibration exposure overlap, verify covariate terms in the calibration model, and avoid relying on mean substitution alone to assess curvature. Without individual validation data, corrected-score estimators~\citep{richardson2025} and nonparametric deconvolution estimators~\citep{huang2023} may be considered when sufficient information about the measurement error distribution is available. SIMEX and external regression calibration remain practical options for outcome-model parameters and sensitivity checks. Across all workflows, simulation studies should report the proportion of datasets yielding an interval alongside conditional coverage so design failures are not obscured, and applied studies should weigh expanding validation measurements against enlarging the main study alone.

Several limitations of our review and simulation design should be noted when interpreting these findings. Our simulations drew internal validation areas at random from the main study, while real environmental monitoring networks are often sited preferentially near population centers or emission sources, and many studies rely on external validation data whose calibration or error-variance relationships may not transport across regions or time periods. We also generated independent errors across areas rather than spatially or spatiotemporally correlated prediction errors typical of environmental exposure models. In addition, the simulation examined a single continuous area-level exposure with error-free confounders and outcomes, leaving aside multi-pollutant co-exposures, spatial misalignment between ambient monitors and personal exposure, and concurrent measurement error in covariates or health outcomes. Within the simulated workflows, the Gaussian working outcome likelihood may also affect MI-BART exposure imputation through outcome feedback under the Poisson data-generating mechanism. Moreover, the classical and Berkson scenarios yield equivalent conditional exposure distributions following ideal regression calibration, which helps explain the similar performance of the corrected estimators across those two mechanisms. Finally, we evaluated two representative internal-validation workflows under fixed smoothing bandwidths, leaving external-validation designs and other causal error-correction estimators, such as corrected-score and deconvolution methods, for future comparison.

These limitations point to concrete directions for future methodological research. First, further methodological work is needed to account for spatially correlated and heteroscedastic exposure prediction errors in causal analyses. An important related challenge is determining when measurement error relationships estimated from monitoring networks or external validation studies can be transported to the target population. Second, integrating measurement error correction more systematically into doubly robust and flexible continuous-exposure causal estimators could reduce sensitivity to matching failure on one side and parametric error-likelihood misspecification on the other. Third, extending causal error-correction frameworks to correlated multi-pollutant mixtures, time-varying longitudinal exposures, and concurrent confounder error remains an open priority, alongside systematic sensitivity analyses when validation data are sparse or absent. Ultimately, credible causal inference with error-prone environmental exposures depends on matching the measurement error model, auxiliary measurement information, and causal estimator to the scientific target contrast and assessing robustness across plausible error structures.

\section*{Author Contributions}

\textbf{Yiran Wang:} Conceptualization, Methodology, Investigation, Visualization, Writing – original draft.\\
\textbf{Yiming Peng:} Software, Formal analysis, Data curation, Writing – review \& editing.\\
\textbf{Xiao Wu:} Conceptualization, Writing – review \& editing.\\
\textbf{Kuan Liu:} Conceptualization, Methodology, Writing – review \& editing, Supervision.

\section*{Disclosure Statement}

X.W. is employed by Meta, and serves as an independent director of Pine Tree Acquisition Corp. This work is unrelated to his employment at Meta and was conducted independently of the companies. The other authors have no competing interests to declare.

\section*{Funding}

We acknowledge the support of the Government of Canada's New Frontiers in Research Fund (NFRF, NFRFE-2025-01045). This work was also supported by the National Institute of Neurological Disorders and Stroke of the National Institutes of Health (RF1NS144268). Y. W. is supported by the Natural Sciences and Engineering Research Council of Canada (NSERC) through a Canada Impact+ Research Training Award at the postdoctoral level (CIRTA-P-614400-2026). K. L. is supported by the Canada Research Chairs Program.

\section*{Declaration of Generative AI Use}

The authors used Gemini 4 Neon, Claude Opus 5.5, and GPT-6 Astra to refine the language and improve the clarity of the manuscript. Gemini 4 Neon was also used to assist with the visual design of Figure~\ref{fig:decision-tree}, which was created by the authors in Microsoft PowerPoint. Claude Sonnet 5.5 was used to assist with coding for the simulation study. The authors reviewed and revised all AI-assisted material, checked the code and its outputs, verified the originality and accuracy of the content and references, and take full responsibility for the integrity of the manuscript. The authors have reviewed the tools' terms of use and confirmed that these uses are suitable for publication.

\section*{Data Availability Statement}

The simulation code and summary results are openly available on GitHub at \url{https://github.com/Emmett-Peng/measurement-error-causal-sim}.

\bibliographystyle{plainnat}
\bibliography{ref}

\end{document}


\pdfbookmark[0]{Supplementary Material}{supplement}

{\LARGE\bfseries Supplementary Material\par}
\vspace{0.2\baselineskip}
{\large Evaluating measurement error correction methods for causal inference with environmental exposures\par}
\vspace{0.15\baselineskip}
{\normalsize Yiran Wang, Yiming Peng, Xiao Wu, and Kuan Liu\par}
\vspace{0.3\baselineskip}
\noindent\rule{\textwidth}{0.6pt}
\vspace{0.4\baselineskip}

\paragraph{Simulation settings.}
Table~\ref{tab:s1} lists the 32 parameter combinations underlying the four main comparisons and the four additional checks in the simulation study. Each setting comprises 500 simulated datasets of independent areas. In the benchmark setting, each dataset has 1,000 areas with 100 randomly selected for validation, classical constant-variance error at conditional reliability $\rho^2=0.5$, the weaker exposure--confounder association, and no quadratic confounder term in the mortality model, so $b=0$. At the original signal strength, the endpoint contrast $\theta$ equals 0.09 for both exposure--response shapes and measures the difference in log population mean mortality rates at 7.7 versus 5.9~$\mu\text{g}/\text{m}^3$. The midpoint curvature contrast $\Delta$, defined as $\log\mu(6.8)-\{\log\mu(5.9)+\log\mu(7.7)\}/2$, equals 0 for the log-linear response and approximately $-0.0128$ for the curved response. Four additional checks either tripled the exposure--response function $f(a)$, yielding $\theta=0.27$ with $\Delta=0$ or approximately $-0.0384$, or set the recorded exposure equal to the true exposure, $W=A$.

\paragraph{Performance across settings.}
Table~\ref{tab:s2} reports bias, root mean squared error, mean 95\% confidence interval width, and coverage for both $\theta$ and $\Delta$ across all 32 settings. Results are shown for regression calibration with generalized propensity score matching, denoted RC-GPS, and multiple imputation with Bayesian additive regression trees, denoted MI-BART, alongside their naive and oracle counterparts. Naive analyses used the recorded exposure $W$, whereas oracle analyses used the true exposure $A$ for every area. We calculated bias and root mean squared error across datasets that produced a valid point estimate for the contrast. For each applicable method and setting, interval yield was the proportion of all 500 datasets for which the method reported an interval. Overall coverage used the same denominator and counted datasets whose reported interval contained the true contrast. Conditional coverage was the proportion of reported intervals that contained the true contrast. Under the zero-error checks, each naive estimator reproduced its oracle counterpart, and MI-BART did not apply by design. When the curved exposure--response function was tripled, bias for $\Delta$ was $0.0162$ for RC-GPS and $-0.0009$ for MI-BART.

\paragraph{Paired comparisons on shared datasets.}
Table~\ref{tab:s3} reports bias and root mean squared error for each pair of fits using only the datasets in which both fits produced a valid point estimate of the contrast. Panel~A compares fits within the GPS family and within the BART family. When the recorded exposure followed $W=A+C_1^2+U$, we also compared fits that omitted or included $C_1^2$ in the RC-GPS calibration model or the MI-BART measurement model. Under the curved response, RC-GPS produced an estimate of $\theta$ in 335 of the 500 datasets when the calibration model omitted $C_1^2$ and in all 500 when it included the term, as shown in Table~\ref{tab:s2}. On the 335 datasets shared by both fits, including $C_1^2$ lowered root mean squared error for $\theta$ from 0.0595 to 0.0499 and shifted bias from $0.0043$ to $-0.0264$.

Panel~B compares RC-GPS with MI-BART under the log-linear response with $b=0$. MI-BART produced estimates in all 500 datasets in each setting. Under the weaker exposure--confounder association, RC-GPS also produced estimates in all 500 datasets at both levels of conditional reliability. Under the stronger association, the paired comparison included 450 datasets at $\rho^2=0.8$ and 236 at $\rho^2=0.5$.

\paragraph{Bootstrap sensitivity.}
Table~\ref{tab:s4} examines how the 80-resample requirement affected GPS-based confidence intervals. Specifically, reporting an interval for a given contrast required a valid estimate in at least 80 of the 100 $m$-out-of-$n$ bootstrap resamples. We selected the matching settings in the full sample and held them fixed across resamples. We recorded covariate balance in each resample as a diagnostic and used all valid estimates for the contrast when calculating its bootstrap variance. Removing the 80-resample requirement affected only RC-GPS in the two settings with 500 areas per dataset. For each response shape and contrast, the number of datasets with a reported interval rose from 469 to 472 of 500. All three additional intervals contained the true contrast, raising overall coverage by 0.6 percentage points. Both rules used the same full-sample point estimates.

Setting IDs 01 through 32 link the simulation parameters in Table~\ref{tab:s1} to the corresponding results in Tables~\ref{tab:s2}--\ref{tab:s4}.

\clearpage
\pdfbookmark[1]{Table S1. Simulation settings}{bookmark-s1}
\begingroup
\fontsize{8.9}{11.5}\selectfont
\setlength{\tabcolsep}{3.6pt}
\renewcommand{\arraystretch}{1.08}
\begin{longtable}{@{}rlll cc rr lc@{}}
\caption{Simulation settings across the four main comparisons and four additional checks. Setting IDs identify the same parameter combinations across Tables~\ref{tab:s1}--\ref{tab:s4}, with 500 simulated datasets per setting. Assoc.\ denotes the exposure--confounder association, Valid.\ gives the number of validated areas with a reference measurement, and the Signal multiplier scales $f(a)$. IDs 09 and 10 are the log-linear and curved benchmarks. The $C_1^2$ shift enters the measurement model $W=A+C_1^2+U$, whereas $b$ controls the separate quadratic confounder term in the mortality model. In the heteroscedastic settings, conditional error variance depends on $C_3$, and $\rho^2$ reflects reliability at the average error variance. Zero error denotes $W=A$.}\label{tab:s1}\\
\toprule
ID & Comparison & Response & Assoc. & $\rho^2$ & $b$ & Areas & Valid. & Error & Signal\\
\midrule\endfirsthead
\multicolumn{10}{@{}l}{\small\textit{Table \thetable. Simulation settings (continued)}}\\[3pt]
\toprule
ID & Comparison & Response & Assoc. & $\rho^2$ & $b$ & Areas & Valid. & Error & Signal\\
\midrule\endhead
\midrule
\multicolumn{10}{r@{}}{\footnotesize Continued on the next page}\\
\endfoot
\bottomrule\endlastfoot
01 & Reliability \& association & Log-linear & Weaker & 0.8 & 0 & 1,000 & 100 & Classical & $1\times$\\[2.2pt]
02 & Reliability \& association & Curved & Weaker & 0.8 & 0 & 1,000 & 100 & Classical & $1\times$\\[2.2pt]
03 & Reliability \& association & Log-linear & Stronger & 0.8 & 0 & 1,000 & 100 & Classical & $1\times$\\[2.2pt]
04 & Reliability \& association & Curved & Stronger & 0.8 & 0 & 1,000 & 100 & Classical & $1\times$\\[2.2pt]
05 & Reliability \& association & Log-linear & Weaker & 0.8 & 0.1 & 1,000 & 100 & Classical & $1\times$\\[2.2pt]
06 & Reliability \& association & Curved & Weaker & 0.8 & 0.1 & 1,000 & 100 & Classical & $1\times$\\[2.2pt]
07 & Reliability \& association & Log-linear & Stronger & 0.8 & 0.1 & 1,000 & 100 & Classical & $1\times$\\[2.2pt]
08 & Reliability \& association & Curved & Stronger & 0.8 & 0.1 & 1,000 & 100 & Classical & $1\times$\\
\end{longtable}
\endgroup

\clearpage
\pdfbookmark[1]{Table S2. Performance by setting and method}{bookmark-s2}
\begingroup
\fontsize{8.8}{11.1}\selectfont
\setlength{\tabcolsep}{3.4pt}
\renewcommand{\arraystretch}{1.05}
\begin{longtable}{@{}rl rr r rrrrr rrrrr@{}}
\caption{Point-estimate and 95\% confidence interval performance by setting and method. Est.\ and CI count datasets with valid point estimates and reported intervals, which were identical for $\theta$ and $\Delta$ within each setting and method. Yield, Cond., and All report interval yield, conditional coverage, and overall coverage as percentages, respectively. Width denotes the mean width of reported intervals. A superscript $+$ marks the correctly specified fit including $C_1^2$ in the measurement or calibration model. A dash marks an undefined measure or an inapplicable fit.}\label{tab:s2}\\
\toprule
\multicolumn{2}{l}{} & \multicolumn{3}{c}{Availability} & \multicolumn{5}{c}{Endpoint contrast $\theta$} & \multicolumn{5}{c}{Midpoint contrast $\Delta$}\\
\cmidrule(lr){3-5}\cmidrule(lr){6-10}\cmidrule(l){11-15}
ID & Method & Est. & CI & Yield & Bias & RMSE & Width & Cond. & All & Bias & RMSE & Width & Cond. & All\\
\midrule\endfirsthead
\multicolumn{15}{@{}l}{\small\textit{Table \thetable. Point-estimate and 95\% confidence interval performance by setting and method (continued)}}\\[3pt]
\toprule
\multicolumn{2}{l}{} & \multicolumn{3}{c}{Availability} & \multicolumn{5}{c}{Endpoint contrast $\theta$} & \multicolumn{5}{c}{Midpoint contrast $\Delta$}\\
\cmidrule(lr){3-5}\cmidrule(lr){6-10}\cmidrule(l){11-15}
ID & Method & Est. & CI & Yield & Bias & RMSE & Width & Cond. & All & Bias & RMSE & Width & Cond. & All\\
\midrule\endhead
\midrule
\multicolumn{15}{r@{}}{\footnotesize Continued on the next page}\\
\endfoot
\bottomrule\endlastfoot
01 & Naive-GPS & 500 & 500 & 100.0 & $-$0.0321 & 0.0520 & 0.1578 & 89.2 & 89.2 & 0.0038 & 0.0403 & 0.1258 & 89.6 & 89.6\\*
01 & RC-GPS & 500 & 500 & 100.0 & $-$0.0147 & 0.0432 & 0.1784 & 96.0 & 96.0 & 0.0009 & 0.0368 & 0.1301 & 92.4 & 92.4\\*
01 & Oracle-GPS & 500 & 500 & 100.0 & $-$0.0153 & 0.0423 & 0.1528 & 93.2 & 93.2 & $-$0.0007 & 0.0371 & 0.1212 & 89.2 & 89.2\\*
01 & Naive-BART & 500 & 500 & 100.0 & $-$0.0171 & 0.0190 & 0.0317 & 44.2 & 44.2 & $-$0.0001 & 0.0047 & 0.0180 & 94.6 & 94.6\\*
01 & MI-BART & 500 & 500 & 100.0 & 0.0089 & 0.0151 & 0.0485 & 89.2 & 89.2 & 0.0001 & 0.0086 & 0.0336 & 96.0 & 96.0\\*
01 & Oracle-BART & 500 & 500 & 100.0 & 0.0009 & 0.0080 & 0.0302 & 94.2 & 94.2 & $-$0.0003 & 0.0043 & 0.0170 & 94.0 & 94.0\\[2.2pt]
02 & Naive-GPS & 500 & 500 & 100.0 & $-$0.0331 & 0.0524 & 0.1575 & 88.6 & 88.6 & 0.0094 & 0.0412 & 0.1258 & 88.8 & 88.8\\*
02 & RC-GPS & 500 & 500 & 100.0 & $-$0.0207 & 0.0455 & 0.1766 & 94.4 & 94.4 & 0.0025 & 0.0368 & 0.1301 & 92.0 & 92.0\\
\end{longtable}
\endgroup

\clearpage
\pdfbookmark[1]{Table S3. Paired comparisons}{bookmark-s3}
\begingroup
\fontsize{8.8}{11.1}\selectfont
\setlength{\tabcolsep}{3.25pt}
\renewcommand{\arraystretch}{1.05}
\begin{longtable}{@{}rllr rrrr rrrr@{}}
\caption{Paired comparisons of point estimates. Paired $n$ gives the number of datasets in which both fits produced a valid point estimate. Bias and RMSE for both fits were calculated on these same datasets. The paired sample size was the same for $\theta$ and $\Delta$. Superscript $+$ marks the correctly specified fit including $C_1^2$ in the measurement or calibration model. Zero paired datasets give undefined summaries, and a dash for Paired $n$ marks an inapplicable comparison.}\label{tab:s3}\\
\toprule
\multicolumn{4}{l}{} & \multicolumn{4}{c}{Endpoint contrast $\theta$} & \multicolumn{4}{c}{Midpoint contrast $\Delta$}\\
\cmidrule(lr){5-8}\cmidrule(l){9-12}
ID & Fit A & Fit B & Paired $n$ & Bias A & Bias B & RMSE A & RMSE B & Bias A & Bias B & RMSE A & RMSE B\\
\midrule\endfirsthead
\multicolumn{12}{@{}l}{\small\textit{Table \thetable. Paired comparisons of point estimates (continued)}}\\[3pt]
\toprule
\multicolumn{4}{l}{} & \multicolumn{4}{c}{Endpoint contrast $\theta$} & \multicolumn{4}{c}{Midpoint contrast $\Delta$}\\
\cmidrule(lr){5-8}\cmidrule(l){9-12}
ID & Fit A & Fit B & Paired $n$ & Bias A & Bias B & RMSE A & RMSE B & Bias A & Bias B & RMSE A & RMSE B\\
\midrule\endhead
\midrule
\multicolumn{12}{r@{}}{\footnotesize Continued on the next page}\\
\endfoot
\bottomrule\endlastfoot
\multicolumn{12}{@{}l}{\textbf{Panel A.} Comparisons within the GPS and BART families}\\*
01 & Naive-GPS & RC-GPS & 500 & $-$0.0321 & $-$0.0147 & 0.0520 & 0.0432 & 0.0038 & 0.0009 & 0.0403 & 0.0368\\*
01 & Naive-GPS & Oracle-GPS & 500 & $-$0.0321 & $-$0.0153 & 0.0520 & 0.0423 & 0.0038 & $-$0.0007 & 0.0403 & 0.0371\\*
01 & RC-GPS & Oracle-GPS & 500 & $-$0.0147 & $-$0.0153 & 0.0432 & 0.0423 & 0.0009 & $-$0.0007 & 0.0368 & 0.0371\\*
01 & Naive-BART & MI-BART & 500 & $-$0.0171 & 0.0089 & 0.0190 & 0.0151 & $-$0.0001 & 0.0001 & 0.0047 & 0.0086\\*
01 & Naive-BART & Oracle-BART & 500 & $-$0.0171 & 0.0009 & 0.0190 & 0.0080 & $-$0.0001 & $-$0.0003 & 0.0047 & 0.0043\\*
01 & MI-BART & Oracle-BART & 500 & 0.0089 & 0.0009 & 0.0151 & 0.0080 & 0.0001 & $-$0.0003 & 0.0086 & 0.0043\\[2.2pt]
02 & Naive-GPS & RC-GPS & 500 & $-$0.0331 & $-$0.0207 & 0.0524 & 0.0455 & 0.0094 & 0.0025 & 0.0412 & 0.0368\\
\end{longtable}
\endgroup

\clearpage
\pdfbookmark[1]{Table S4. Bootstrap sensitivity}{bookmark-s4}
\begingroup
\fontsize{9}{12}\selectfont
\setlength{\tabcolsep}{3.8pt}
\renewcommand{\arraystretch}{1.08}
\begin{longtable}{@{}rllr rrrr rrrr@{}}
\caption{Sensitivity of RC-GPS confidence intervals to removing the 80-resample bootstrap threshold. Only settings with a change are shown. Each had 500 areas per dataset and 500 simulated datasets. Covered counts reported intervals containing the true contrast. Cond.\ and All report percentage coverage among reported intervals and across all 500 datasets, respectively.}\label{tab:s4}\\
\toprule
\multicolumn{4}{l}{} & \multicolumn{4}{c}{At least 80 valid resamples} & \multicolumn{4}{c}{Threshold removed}\\
\cmidrule(lr){5-8}\cmidrule(l){9-12}
ID & Response & Contrast & Est. & CIs & Covered & Cond. & All & CIs & Covered & Cond. & All\\
\midrule\endfirsthead
\multicolumn{12}{@{}l}{\small\textit{Table \thetable. Sensitivity of RC-GPS confidence intervals to removing the 80-resample bootstrap threshold (continued)}}\\[3pt]
\toprule
\multicolumn{4}{l}{} & \multicolumn{4}{c}{At least 80 valid resamples} & \multicolumn{4}{c}{Threshold removed}\\
\cmidrule(lr){5-8}\cmidrule(l){9-12}
ID & Response & Contrast & Est. & CIs & Covered & Cond. & All & CIs & Covered & Cond. & All\\
\midrule\endhead
\midrule
\multicolumn{12}{r@{}}{\footnotesize Continued on the next page}\\
\endfoot
\bottomrule\endlastfoot
18 & Log-linear & $\theta$ & 472 & 469 & 466 & 99.4 & 93.2 & 472 & 469 & 99.4 & 93.8\\[2.2pt]
18 & Log-linear & $\Delta$ & 472 & 469 & 466 & 99.4 & 93.2 & 472 & 469 & 99.4 & 93.8\\[2.2pt]
26 & Curved & $\theta$ & 472 & 469 & 467 & 99.6 & 93.4 & 472 & 470 & 99.6 & 94.0\\[2.2pt]
26 & Curved & $\Delta$ & 472 & 469 & 464 & 98.9 & 92.8 & 472 & 467 & 98.9 & 93.4\\[2.2pt]
\end{longtable}
\endgroup